\documentclass[11pt,a4paper]{article}
\usepackage{fullpage}
\usepackage[T1]{fontenc}
\usepackage{lmodern}
\usepackage{microtype}
\usepackage{authblk}

\usepackage[font=small, labelfont=bf, skip=4pt]{caption}
\newcommand{\uaisizes}{\renewcommand{\tiny}{\fontsize{5}{6}\selectfont}%
  \renewcommand{\scriptsize}{\fontsize{7}{8}\selectfont}%
  \renewcommand{\footnotesize}{\fontsize{8}{9.5}\selectfont}%
  \renewcommand{\small}{\fontsize{9}{11}\selectfont}%
  \renewcommand{\normalsize}{\fontsize{10}{12}\selectfont}%
  \fontfamily{ptm}\selectfont\normalsize}

\usepackage[american]{babel}
\usepackage{natbib}
\usepackage{mathtools}
\usepackage{booktabs}
\usepackage{multirow}
\usepackage{amssymb}
\usepackage{amsfonts,amsthm}
\usepackage{graphicx}
\usepackage{float}
\usepackage{xcolor}
\usepackage{tikz}
\usetikzlibrary{arrows.meta,positioning,calc}

\usepackage[colorlinks, linkcolor=blue!50!black, citecolor=blue!50!black, urlcolor=blue!50!black]{hyperref}

\newcommand{\GLIPcut}{GLIP-cut}
\newcommand{\SEP}{\mathrm{SEP}}
\newcommand{\SHD}{\mathrm{SHD}}
\newcommand{\st}{\mathsf{s}}
\newcommand{\hd}{\mathsf{h}}
\newcommand{\tl}{\mathsf{t}}
\newcommand{\cQ}{\mathcal{Q}}
\newcommand{\cG}{\mathcal{G}}
\newcommand{\cH}{\mathcal{H}}
\newcommand{\cM}{\mathcal{M}}

\newcommand{\conn}{c}
\newcommand{\an}{\mathrm{an}}

\newtheorem{thm}{Theorem}
\newtheorem{lem}[thm]{Lemma}

\theoremstyle{definition}
\newtheorem{definition}[thm]{Definition}

\theoremstyle{remark}

\title{Reachability and Cutting Planes for Exact Graph Learning}

\author[1]{Lucas Kook}
\author[1]{S\o{}ren Wengel Mogensen}
\affil[1]{Center for Statistics, Department of Finance, Copenhagen Business School, Copenhagen, Denmark}
\date{}

\begin{document}
\maketitle

\begin{abstract} Exact graph learning finds a graph whose separation model
agrees best with a collection of conditional independence tests and certifies
that no better graph exists. The integer-programming framework GLIP solves this
problem for (acyclic) directed graphs, (acyclic) directed mixed graphs and chain
graphs by tracking the lengths of shortest connecting paths (the min-length encoding). With fractional
edge variables, however, these length constraints are satisfied by almost any lengths, the linear
relaxation gives bounds close to zero, and optimality is rarely certified beyond
small graphs. We propose a different formulation of the same problem. Connection
given a conditioning set is reachability in a small state graph whose
transitions are each enabled by a single edge, so separated test decisions
become closure inequalities and dependent ones become cut inequalities,
separated on demand. The formulation is exact, links connection to the edges
without large constants, and admits further valid inequalities from local
consistency on node triples. In a wide range of simulation and benchmark
settings, with identical tests and warm starts, the new encoding certifies 76\%
of the fits instead of 57\%, including every fit certified before, with the same
optimal loss, and is faster by a median factor of 8.9 on the fits in which the slower encoding takes at least a second. Beyond the range where it certifies, it still improves PC and
FCI solutions in most fits. On a production-line benchmark with 16 observed variables, it certifies most fits on one station, where the min-length
encoding certifies few, and on a harder station, starting from the PC or FCI graph, it finds graphs that contradict 49\% to 83\% fewer test decisions.
\end{abstract}

\section{Introduction}\label{sec:intro}

Learning a graph from conditional independence tests is a central approach to
causal discovery \citep{spirtes2000causation}. Constraint-based algorithms such
as PC and FCI decide each edge by a sequence of individual tests
\citep{Spirtes1991,zhang2008completeness}, so a single wrong decision
may propagate, as the test decisions are in general not the separation model of
any graph \citep{colombo2014orderindependent}. An alternative is to look for a
graph whose separation model agrees best with all test decisions jointly and to
solve this problem exactly. Exact solutions have been obtained by SAT and answer
set programming (ASP) \citep{hyttinen2013discovering,hyttinen2014constraint,triantafillou2015constraint,magliacane2016ancestral},
branch and bound \citep{rantanen2020discovering} and integer programming
\citep{eberhardt2025discovering,kook2026exact}; Bayesian estimates of the
reliability of individual statements can serve as weights
\citep{claassen2012bayesian}. An exact solver returns a
globally optimal graph together with a certificate, a lower bound that matches
the loss of the returned graph; if a time limit is reached before finding or certifying the optimum, it still returns
a graph and a bound, and the gap between them measures how far the graph can be
from optimal. A certificate thus separates two sources of error of a
learned graph: with a certified optimum, the remaining errors are due to the
tests and the loss, not to the search.

\citet{kook2026exact} propose the min-length encoding, which encodes the problem as a mixed-integer program that tracks the lengths of shortest connecting paths, so that the
size of the program grows linearly in the number of tests rather than
factorially, as with a variable per path \citep{eberhardt2025discovering}. GLIP
covers DAGs, acyclic directed mixed graphs (ADMGs) and chain graphs under $d$-,
$m$- and $c$-separation, is agnostic to the test, and was faster than ASP \citep{hyttinen2014constraint} in most settings. It certifies
optimality, however, only for small graphs: in the simulations of
\citet{kook2026exact}, fewer than half of the fits with eight nodes and all
conditioning sets were certified within 300\,s. The reason is the linear
relaxation. Shortest-path lengths are tied to the edges by big-$M$
constraints, that is, constraints with a large constant $M$ that bind only
when an edge variable is exactly one and are switched off otherwise. With
fractional edge variables these constraints are satisfied by almost any lengths, and the lower bound from the relaxation stays close to zero, so the
solver must enumerate a large part of the search space to prove optimality.

\paragraph{Contributions.} We give a new integer-programming formulation of
GLIP's learning problem, the \emph{cut encoding}, and call the resulting method
\GLIPcut{}. It has the same objective and the same feasible graphs; only the
way connection is linked to the edge variables changes.
\begin{itemize}
  \item We write $d$-, $m$- and $c$-connection given a conditioning set as
  reachability in a state graph with $O(d)$ states, whose transitions are each
  enabled by the presence of a single edge (Section~\ref{sec:encoding}). For chain
  graphs the states track the sections of a walk
  \citep{studeny1998chain}.
  \item Separated decisions become closure inequalities and dependent
  decisions become cut inequalities, which are added on demand by graph search
  at integer solutions and by minimum cuts at the root
  (Section~\ref{sec:mip}). We prove that the formulation is exact
  (Theorem~\ref{thm:exact}) and show that its relaxation contains the walk and
  flow relaxations of connectivity, which remain informative for fractional
  edges.
  \item We add two families of valid inequalities: joint cuts that couple
  dependent and separated decisions with the same source and conditioning set,
  and subset consistency cuts that use the fact that the separation statements
  among any three nodes form one of eleven local graphical independence models
  (Section~\ref{sec:strength}).
  \item On all simulation, benchmark and timing settings of
  \citet{kook2026exact} with identical data, tests and warm starts, \GLIPcut{}
  certifies 76\% instead of 57\% of the fits, is faster in 92\% of the fits in which the slower encoding takes at least a second, and finds the same optimal loss wherever both
  encodings certify (Section~\ref{sec:rerun}). Under weak learning ($k=1$) it certifies half of the DAG and 0.70 of the ADMG fits with 13 nodes within 300\,s on one thread, and nine of ten chain-graph fits with six nodes, where the min-length encoding certifies none, and beyond that it
  still improves the PC and FCI solutions in 85\% of the fits
  (Section~\ref{sec:scaling}). On a production-line benchmark with a known
  true graph and a nonlinear data-generating mechanism \citep{goebler2024causalassembly}, it
  certifies 28 of 30 DAG and 22 of 30 ADMG fits with 16 nodes on one station
  (min-length: 8 and 3), and on a harder station, starting from the PC or FCI graph, it reduces the loss by 83\% and 49\% and the separation error
  from 0.15 to 0.07 and from 0.50 to 0.40
  (Section~\ref{sec:ca}).  
  \item The cut encoding is implemented in the R package \texttt{glip} (\texttt{learn\_graph(..., encoding = "cuts")}); code and data for all experiments are available at \url{https://github.com/LucasKook/glip/releases/tag/cut-encoding-paper}.
\end{itemize}

\paragraph{Related work.} Integer programming with cutting planes is the
state of the art for exact score-based learning of Bayesian networks, where
acyclicity is enforced by cluster inequalities added on demand
\citep{jaakkola2010learning,cussens2011bayesian,bartlett2017integer,cussens2017bayesian}; see also dynamic programming,
shortest-path search and constraint programming
\citep{koivisto2004exact,silander2006simple,yuan2013shortest,vanbeek2015constraint}.
These methods optimize a decomposable score of the parent sets. With tests of conditional independence, the loss of exact graph learning depends on the separation statements of the entire
graph, which are not decomposable. Exact methods that learn from independence
tests encode separation
either through paths \citep{hyttinen2013discovering,eberhardt2025discovering},
through logic programs whose grounding grows with the number of statements
\citep{hyttinen2014constraint}, or through shortest-path lengths
\citep{kook2026exact}. Our state graphs are related to the Bayes-ball algorithm
for $d$-separation \citep{shachter1998bayesball} and to the reachability
formulation of separation \citep{geiger1990identifying}; the cut and flow
inequalities are the standard strong relaxations of connectivity in network
design \citep{magnanti1995optimal}. Integer programming has also been used under
parametric assumptions \citep{chen2021integer,dash2025integer}. Score-based methods
typically rely on a likelihood, and hence on a parametric model, and with
latent variables their scores no longer decompose over parent sets. The loss
of exact graph learning uses only the decisions of conditional independence
tests, which can be nonparametric \citep{shah2020hardness,kook2024algorithm}:
it needs no assumptions on the data beyond those of the tests and applies
unchanged to ADMGs and chain graphs, at the price of a loss that depends on
the whole graph. Restricting
conditioning sets to small sizes reduces the number of tests and identifies a
weak equivalence class \citep{spirtes2001anytime,kocaoglu2024characterization,
mogensen2025weak}; this is the regime in which the cut encoding scales furthest.  

\section{Background}\label{sec:background}

\paragraph{Graphs.} We consider three classes of graphs on the nodes
$V=\{1,\dots,d\}$: DAGs, with directed edges $a\to b$ and no directed cycles;
ADMGs, with directed and bidirected edges $a\leftrightarrow b$ and no directed
cycles; and chain graphs, with directed and undirected edges $a-b$ and no
partially directed cycles, that is, no cycles with at least one directed edge such that every directed edge on the cycle is traversed from tail to head. We write $\cG_d$ for the class considered. Edges
are encoded by binary variables $x_e$, one for each possible edge $e\in E$. In DAGs and chain graphs at most one edge joins two
nodes; ADMGs may have a directed and a bidirected edge between the same pair.
GLIP also covers the cyclic counterparts, directed graphs and directed mixed
graphs, and so does the cut encoding (Appendix~\ref{app:impl}); we focus on
the acyclic classes.

\paragraph{Separation.} A walk from $i$ to $j$ is a sequence of nodes and edges
$i=v_0,e_1,v_1,\dots,e_L,v_L=j$ with $L\ge1$, in which $e_l$ joins $v_{l-1}$ and $v_l$; nodes may repeat. An inner node $v_l$ is a \emph{collider} if $e_l$ and $e_{l+1}$ both have an arrowhead at $v_l$, and a \emph{noncollider}
otherwise. In DAGs and ADMGs, $i$ and $j$ are $m$-connected given $C\subseteq
V\setminus\{i,j\}$ if there is a walk from $i$ to $j$ whose colliders are all in
$C$ and whose noncolliders are all outside $C$; otherwise they are
$m$-separated, and in DAGs $m$-separation is $d$-separation
\citep{richardson2002ancestral}. This walk form is equivalent to the usual path
form, in which colliders need only be ancestors of $C$, since a walk may descend
from a collider to a node of $C$ and return. In LWF chain graphs, we use
$c$-separation \citep{lauritzen1996graphical,studeny1998chain}: a \emph{section}
of a walk is a maximal subwalk of undirected edges, and an inner node $v_l$ whose adjacent edges $e_l$ and $e_{l+1}$ are both directed forms a section on its own. A section is a
\emph{collider section} if the edges before and after it both point into it. A
walk is $c$-connecting given $C$ if every collider section contains a node of
$C$ and no other section does, and $i$ and $j$ are $c$-separated given $C$ if
no such walk exists \citep{studeny1998chain}. For a graph $G$ and a triple
$q=(i,j,C)$ we write $\conn_q(G)=1$ if $i$ and $j$ are connected given $C$ in
$G$, and $\conn_q(G)=0$ otherwise.

\paragraph{Learning problem.} Let $\cQ$ be a collection of triples
$q=(i,j,C)$ with $i\ne j$ and $i,j\notin C$, for instance all triples with
$|C|\le k$. Full learning, $k=d-2$, targets the Markov equivalence class;
weak learning, with smaller $k$, targets a $k$-weak equivalence class
\citep{kocaoglu2024characterization}; we use the terms of \citet{kook2026exact}. Each triple carries a test decision
$p_q\in\{0,1\}$, with $p_q=1$ if the test of conditional independence of $X_i$
and $X_j$ given $X_C$ rejects at level $\alpha$, and a weight $w_q\ge0$. GLIP
solves
\begin{equation}\label{eq:problem}
  \min_{G\in\cG_d} L(G),\qquad L(G)=\sum_{q\in\cQ} w_q\,\bigl|\conn_q(G)-p_q\bigr|,
\end{equation}
i.e., it minimizes the weighted number of test decisions that the separation model of $G$
contradicts \citep{kook2026exact}. With $w_q=1$, $L(G)$ counts contradicted
decisions. The loss is constant on (weak) equivalence classes, so any member of
an optimal class is a solution, and a representation of the class, such as an
essential graph or a partial ancestral graph, can be computed from it
\citep{kook2026exact}.

\paragraph{Min-length encoding.} GLIP introduces, for each triple, integer
variables for the length of a shortest connecting path and relates them to the
edges by constraints that describe how connecting paths extend and
concatenate; a connection indicator is then a function of these lengths.
Linking lengths to edges needs big-$M$ constants of the order of the longest
possible shortest path. If an edge variable takes a fractional value, say $1/(2d)$, the
length constraints are satisfied with almost any lengths, so the relaxation
does not force any connection and its bound is close to zero. In the implementation of GLIP that we compare with, the min-length encoding has, for each tested statement, between $3d$ and $7d$ variables and about as many constraints (at most $4d$ except for ADMGs under full learning), so $O(d\,|\cQ|)$ of each in total, where $d$ is the number of nodes (Appendix~\ref{app:size}).  

\section{The cut encoding}\label{sec:encoding}

Whether an $m$-connecting walk may pass an inner node depends only on how it arrives
at the node, how it leaves, and whether the node is in $C$. We therefore follow
walks in a graph of states that record the arrival mark. For clarity, \emph{edges} refer to $G$ while \emph{arcs} refer to the state graph defined next. 

\begin{definition}[State graph for $m$-connection]\label{def:states}
For $i\in V$ and $C\subseteq V\setminus\{i\}$, the state graph $\cH_{i,C}$ has
the states $\st$ (the start at $i$) and $(v,\hd)$, $(v,\tl)$ for $v\in V$, meaning
that a walk arrived at $v$ with an arrowhead or with a tail at $v$. Each arc
carries the edge it uses: $\st\to(u,\hd)$ via $i\to u$ or $i\leftrightarrow u$,
and $\st\to(u,\tl)$ via $u\to i$; and for every state $(v,m)$,
\begin{align*}
  (v,m)&\to(u,\hd)\ \text{via}\ v\to u, && \text{if } v\notin C,\\
  (v,m)&\to(u,\tl)\ \text{via}\ u\to v, && \text{if } \mathrm{ok}(v,m),\\
  (v,m)&\to(u,\hd)\ \text{via}\ v\leftrightarrow u, && \text{if } \mathrm{ok}(v,m),
\end{align*}
where $\mathrm{ok}(v,m)$ holds if $m=\hd$ and $v\in C$, or $m=\tl$ and $v\notin
C$. For DAG learning, the arcs with bidirected edges are omitted. The state graph does not depend on a graph: it has an arc for every possible edge, and we write $e(a)$ for the edge of arc $a$. Each arc carries exactly one edge, while one edge can enable several arcs.   For a graph $G$,
$\cH_{i,C}[G]$ is the subgraph of $\cH_{i,C}$ with the same states and only the arcs $a$ whose edge $e(a)$ is in $G$.
\end{definition}

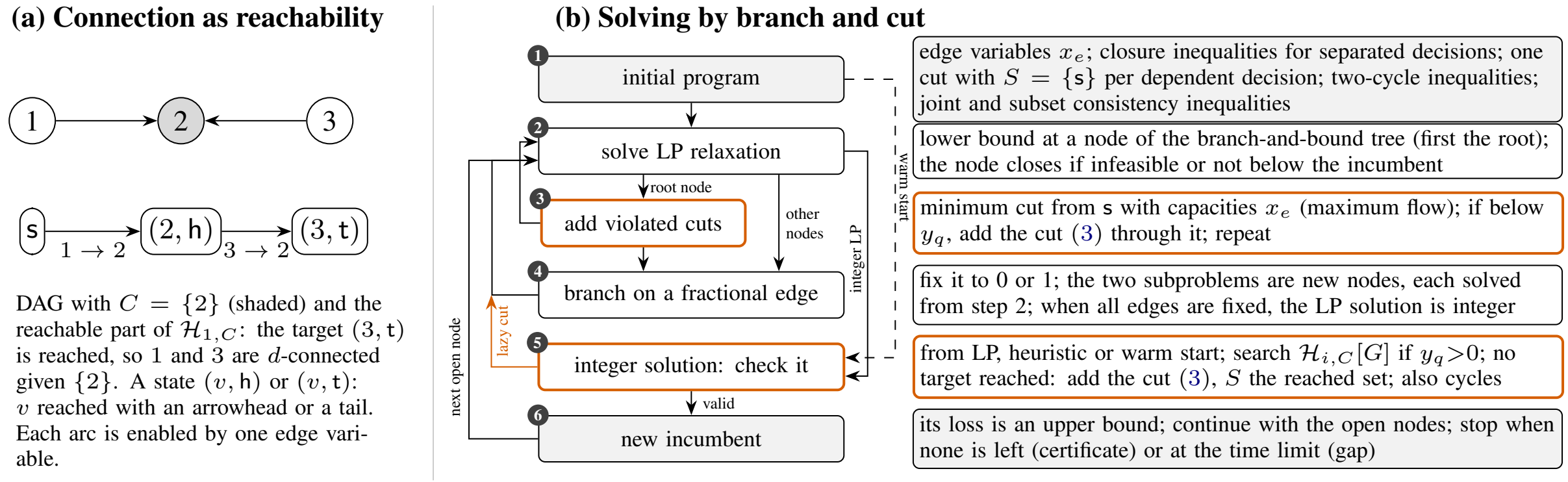
\begin{figure}[t]
  \centering
\definecolor{cutcol}{HTML}{D55E00}
{\uaisizes\resizebox{\textwidth}{!}{%
\begin{tikzpicture}[>={Stealth[length=1.6mm]}, font=\scriptsize, node distance=11mm,
    v/.style={circle, draw, inner sep=1.5pt, minimum size=5mm, font=\small},
    c/.style={circle, draw, fill=black!15, inner sep=1.5pt, minimum size=5mm, font=\small},
    s/.style={rectangle, rounded corners, draw, inner sep=2pt, font=\small,
      minimum height=5mm, anchor=center},
    box/.style={rectangle, rounded corners=2pt, draw, align=center, inner sep=3pt,
      text width=3.1cm, minimum height=5mm, font=\scriptsize},
    note/.style={anchor=west, align=left, text width=6.7cm, font=\scriptsize},
    num/.style={circle, fill=black!75, text=white, inner sep=0.8pt, font=\tiny\bfseries},
    ttl/.style={font=\small\bfseries, anchor=west}]

\node[ttl] at (0, 4.55) {(a) Connection as reachability};
\begin{scope}[shift={(0.35, 3.45)}]
  \node[v] (a) {1};
  \node[c, right=of a] (b) {2};
  \node[v, right=of b] (c) {3};
  \draw[->] (a) -- (b);
  \draw[->] (c) -- (b);
  \node[s] (S) at ([yshift=-12mm]a.center) {$\st$};
  \node[s] (bh) at ([yshift=-12mm]b.center) {$(2,\hd)$};
  \node[s] (ct) at ([yshift=-12mm]c.center) {$(3,\tl)$};
  \draw[->] (S) -- node[below, font=\scriptsize] {$1\to2$} (bh);
  \draw[->] (bh) -- node[below, font=\scriptsize] {$3\to2$} (ct);
  \node[anchor=north west, align=left, text width=4.2cm, font=\scriptsize] at (-0.3, -1.75)
    {DAG with $C=\{2\}$ (shaded) and the reachable part of $\cH_{1,C}$: the
     target $(3,\tl)$ is reached, so $1$ and $3$ are $d$-connected given $\{2\}$. A state $(v,\hd)$ or $(v,\tl)$: $v$ reached with an arrowhead or a tail.
     Each arc is enabled by one edge variable.};
\end{scope}

\begin{scope}[shift={(5.9, 0)}]
\node[ttl] at (0, 4.55) {(b) Solving by branch and cut};
  \def\cx{1.6}\def\dy{0.78}
  \tikzset{nb/.style={rectangle, rounded corners=2pt, draw, anchor=west, align=left,
      text width=6.9cm, inner sep=2pt, font=\scriptsize}}
  \node[box, fill=black!5] (init) at (\cx, 3.9) {initial program};
  \node[box] (lp) at (\cx, 3.9-\dy) {solve LP relaxation};
  \node[box, draw=cutcol, thick, text width=2.0cm] (root) at (\cx-0.52, 3.9-2*\dy) {add violated cuts};
  \node[box] (br) at (\cx, 3.9-3*\dy) {branch on a fractional edge};
  \node[box, draw=cutcol, thick] (int) at (\cx, 3.9-4*\dy) {integer solution: check it};
  \node[box, fill=black!5] (inc) at (\cx, 3.9-5*\dy) {new incumbent};
  \draw[->] (init) -- (lp);
  \draw[->] (lp.south-|root) -- node[right, font=\tiny, inner sep=2pt] {root node} (root);
  \draw[->] (root.west) -- ++(-0.22,0) |- ([yshift=1mm]lp.west);
  \draw[->] (root) -- (br.north-|root);
  \draw[->] ([xshift=9.5mm]lp.south) -- node[right, font=\tiny, inner sep=2pt, align=left] {other\\nodes} ([xshift=9.5mm]br.north);
  \draw[->] (br.west) -- ++(-0.5,0) |- ([yshift=-1mm]lp.west);
  \draw[->, cutcol] (int.west) -- ++(-0.5,0) -- ++(0,\dy);
  \node[font=\tiny, text=cutcol, rotate=90, anchor=north, inner sep=1.5pt] at ($(int.west)+(-0.5,0.5*\dy)$) {lazy cut};
  \draw[->] (inc.west) -- ++(-0.75,0) |- ([yshift=-1mm]lp.west);
  \node[font=\tiny, rotate=90, anchor=south, inner sep=1.5pt] at ($(inc.west)+(-0.75,\dy)$) {next open node};
  \draw[->] (lp.east) -- ++(0.25,0) |- ([yshift=-1mm]int.east);
  \node[font=\tiny, rotate=90, anchor=south, inner sep=1pt] at ($(int.east)+(0.25,1.5*\dy)$) {integer LP};
  \draw[->, dashed] (init.east) -- ++(0.55,0) |- ([yshift=1mm]int.east);
  \node[font=\tiny, rotate=-90, anchor=south, inner sep=1pt] at ($(int.east)+(0.55,2.5*\dy)$) {warm start};
  \draw[->] (int) -- node[right, font=\tiny] {valid} (inc);
  \foreach \n/\nd in {1/init, 2/lp, 3/root, 4/br, 5/int, 6/inc} {
    \node[num] at (\nd.north west) {\n};
  }
  \def\nx{4.0}
  \node[nb, fill=black!5] at (\nx, 3.9) {edge variables $x_e$; closure inequalities for separated decisions; one cut with $S=\{\st\}$ per dependent decision; two-cycle inequalities; joint and subset consistency inequalities};
  \node[nb] at (\nx, 3.9-\dy) {lower bound at a node of the branch-and-bound tree (first the root); the node closes if infeasible or not below the incumbent};
  \node[nb, draw=cutcol, thick] at (\nx, 3.9-2*\dy) {minimum cut from $\st$ with capacities $x_e$ (maximum flow); if below $y_q$, add the cut \eqref{eq:cut} through it; repeat};
  \node[nb] at (\nx, 3.9-3*\dy) {fix it to 0 or 1; the two subproblems are new nodes, each solved from step 2; when all edges are fixed, the LP solution is integer};
  \node[nb, draw=cutcol, thick] at (\nx, 3.9-4*\dy) {from LP, heuristic or warm start; search $\cH_{i,C}[G]$ if $y_q{>}0$; no target reached: add the cut \eqref{eq:cut}, $S$ the reached set; also cycles};
  \node[nb, fill=black!5] at (\nx, 3.9-5*\dy) {its loss is an upper bound; continue with the open nodes; stop when none is left (certificate) or at the time limit (gap)};
\end{scope}
\draw[black!20] (4.7, 3.9-5*0.78-0.45) -- (4.7, 4.7);
\end{tikzpicture}}}
  \caption{Overview of the cut encoding. (a) Connection given $C$ is reachability in a state graph whose arcs are each enabled by one edge (Lemma~\ref{lem:reach}). (b) The integer program is solved by branch and cut. The initial program (step 1) has only polynomially many constraints; the exponentially many cut inequalities for dependent decisions are added when needed. Each LP relaxation (step 2) gives a lower bound. At the root node of the branch-and-bound tree only (step 3), minimum cuts that the fractional edges violate are added, together with violated subset consistency cuts (Section~\ref{sec:strength} and Figure~\ref{fig:local}). Branching on a fractional edge (step 4) creates two nodes, each solved from step 2. Whenever the LP, a heuristic or the warm start gives an integer solution (step 5), each dependent decision is checked by a breadth-first search in the state graph; if the dependence is not realized, the cut through the arcs leaving the reachable states is added as a lazy constraint and the solution is rejected. An accepted graph (step 6) gives an upper bound; the solve ends with a certificate when the bounds meet.}
  \label{fig:overview}
\end{figure}

Definition \ref{def:states} is motivated by the following observations. Leaving $v$ along an edge with a tail at $v$ makes $v$ a noncollider, which
requires $v\notin C$ for the concatenation to be connecting; leaving with an arrowhead at $v$ makes $v$ a collider if
and only if the walk arrived with an arrowhead, which requires $v\in C$, and a
noncollider otherwise. The state graph has $2d+1$ states and $O(d^2)$ arcs;
the states $(i,\hd)$ and $(i,\tl)$ represent walks that return to $i$.

\begin{lem}[Reachability]\label{lem:reach}
For a DAG or ADMG $G$ and $q=(i,j,C)$, $\conn_q(G)=1$ if and only if $(j,\hd)$
or $(j,\tl)$ is reachable from $\st$ in $\cH_{i,C}[G]$.
\end{lem}

The proof (Appendix~\ref{app:proofs}) matches walks and state sequences step by
step. For chain graphs, passing a node depends on the section rather than on a
single arrival mark. The state graph for $c$-connection has states $(v,\tl)$,
for a node in a section entered with a tail or in the source section, which must not contain a node of $C$, and $(v,\hd,\beta)$, for a node in a section entered with an arrowhead, where $\beta=1$ if the section has met a node of $C$. A section entered with an arrowhead may be left with an arrowhead only if $\beta=1$ (collider section) and with a tail only if $\beta=0$. The targets are $(j,\tl)$ and $(j,\hd,0)$, since
the end sections are not collider sections. The full definition and the analogue
of Lemma~\ref{lem:reach} are in Appendix~\ref{app:chain}. In all three
classes, every arc is enabled by the presence of one edge, and no arc requires
the absence of an edge. This gives the property on which the cuts rest.

\begin{lem}[Monotonicity]\label{lem:mono}
If the edge set of $G$ is contained in that of $G'$, then $\conn_q(G)\le
\conn_q(G')$ for every triple $q$.
\end{lem}

Monotonicity holds for the relation between edge sets and connection, not for
the graph class: adding an edge to a DAG can create a cycle. The class is
handled separately, by acyclicity constraints.

\subsection{The integer program}\label{sec:mip}

Group the triples into blocks $b=(i,C)$, so that all triples of a block share
the state graph $\cH_b=\cH_{i,C}$ and differ only in their targets $T_q$, the
target states of $j$. Since separation is symmetric, either endpoint of a triple can serve as the source; we write each triple as $q=(i,j,C)$ with $i>j$ and use the larger endpoint $i$ as the source, so the block of $q$ is $(i,C)$.
Let $\cQ_0$ and $\cQ_1$ be the triples with $p_q=0$ (separated) and $p_q=1$
(dependent). The two kinds of decisions need opposite one-sided descriptions of
connection. For a separated decision the objective pays $w_q\conn_q$ and
favors small values, so it suffices to force the indicator up whenever $j$ is
reachable; for a dependent decision the objective pays $w_q(1-\conn_q)$, so it
suffices to force the indicator down whenever $j$ is not reachable.

\paragraph{Separated decisions: closure.} For every block with a separated
decision, introduce $r^b_\sigma\in[0,1]$ for each state $\sigma$ and the
closure inequalities
\begin{equation}\label{eq:closure}
\begin{aligned}
  r^b_\tau&\ge x_{e(a)} && \text{for arcs } a=\st\to\tau,\\
  r^b_\tau&\ge r^b_\sigma+x_{e(a)}-1 && \text{for arcs } a=\sigma\to\tau\text{.}
\end{aligned}
\end{equation}
  The loss of
$q\in\cQ_0$ is $w_q z_q$ with $z_q\in[0,1]$, $z_q\ge r^b_\tau$ for $\tau\in T_q$.

\paragraph{Dependent decisions: cuts.} For $q\in\cQ_1$, introduce
$y_q\in[0,1]$ with loss $w_q(1-y_q)$ and the cut inequalities
\begin{equation}\label{eq:cut}
  y_q\le\sum_{e\in E(\delta^+(S))}x_e
\end{equation}
for every set of states $S$ with $\st\in S$ and $S\cap T_q=\emptyset$,
where $E(\delta^+(S))$ is the set of edges of the arcs leaving $S$, each edge
counted once.

\paragraph{The program.} With acyclicity constraints $x\in\cG_d$ discussed
below, the cut encoding is
\begin{equation}\label{eq:mip}
  \min_{x,r,z,y}\ \sum_{q\in\cQ_0}w_q z_q+\sum_{q\in\cQ_1}w_q(1-y_q)
  \ \ \text{s.t.\ \eqref{eq:closure}, \eqref{eq:cut}, } x\in\cG_d.
\end{equation}

\begin{thm}[Exactness]\label{thm:exact}
For every $x\in\{0,1\}^E$ that encodes a graph $G_x\in\cG_d$, the minimum of
\eqref{eq:mip} over $(r,z,y)$ equals $L(G_x)$. Hence \eqref{eq:mip} and
\eqref{eq:problem} have the same optimal value, and $G_x$ solves
\eqref{eq:problem} for every optimal solution $(x,r,z,y)$ of \eqref{eq:mip}.
\end{thm}

\begin{proof}[Proof sketch]
Fix $x$. Chaining \eqref{eq:closure} along a path of $\cH_b[G_x]$ from $\st$ to
$\sigma$ gives $r^b_\sigma\ge1$, and the reachability indicator of
$\cH_b[G_x]$ satisfies \eqref{eq:closure}; as the objective increases in $z$,
the minimum is attained at $z_q=\conn_q(G_x)$ by Lemma~\ref{lem:reach}. If a
target of $q\in\cQ_1$ is reachable, every set $S$ in \eqref{eq:cut} is left by
an arc of a reachable path, so $y_q=1$ is feasible; otherwise the reachable set
gives $y_q\le0$. As the objective decreases in $y$, $y_q=\conn_q(G_x)$. The
full proof is in Appendix~\ref{app:proofs}.
\end{proof}

\paragraph{Acyclicity.} Two-cycles are excluded by $x_{a\to b}+x_{b\to
a}\le1$ (chain graphs: $x_{a\to b}+x_{b\to a}+x_{a-b}\le1$). Longer directed
cycles, and partially directed cycles in chain graphs, are excluded by the cycle
inequalities $\sum_{e\in K}x_e\le|K|-1$ for the edge set $K$ of a cycle, added
when an integer solution contains the cycle. Cluster inequalities
\citep{jaakkola2010learning} would be stronger, but cycles are rarely the binding constraint, since the loss already penalizes most cycles through the
separations they destroy.

\paragraph{Separation of the cuts.} There are exponentially many cut
inequalities. At every integer solution, each $q\in\cQ_1$ with $y_q>0$ is
checked by a breadth-first search in $\cH_b[G_x]$; if no target is reachable,
\eqref{eq:cut} with $S$ the reachable set is added. This separation is exact,
so the solver never accepts a dependence that the graph does not have. At the
root node of the branch-and-bound tree, a minimum cut between $\st$ and the
targets with arc capacities $x_{e(a)}$ gives a violated cut \eqref{eq:cut} whenever its capacity is below $y_q$, since \eqref{eq:cut} counts each edge only once One static
cut per dependent decision, with $S=\{\st\}$, is added from the start.  

\paragraph{Solving.} The program is solved by branch and cut \citep{gurobi13} as summarized in Figure~\ref{fig:overview}b; besides the minimum cuts, the joint, lifted and subset consistency cuts of Section~\ref{sec:strength} enter the initial program and the root rounds.

\subsection[Strength of the relaxation]{Strength of the relaxation}\label{sec:strength}

Projecting the closure inequalities onto $r^b_\tau$ gives the walk
inequalities $r^b_\tau\ge1-\sum_{a\in P}(1-x_{e(a)})$ for every path $P$ of
$\cH_b$ from $\st$ to $\tau$, and by the max-flow min-cut theorem
\citep{ford1956maximal}, the cut
inequalities with arc capacities are the projection of a unit flow from $\st$
to the targets of $q$ with capacities $x_{e(a)}$ \citep{magnanti1995optimal}.
Both remain informative for fractional edges: a dependent decision is credited
only to the extent that the edges can carry a unit flow to the target, and a
separated decision is charged as soon as a walk of nearly present edges reaches the target. Big-$M$ length constraints are not necessarily informative: for the travelling salesman problem, potential formulations have provably weaker relaxations than cut formulations \citep{padberg1991analytical,velednitsky2017short}; here we compare the bounds empirically (Appendix~\ref{app:ablation}). The relaxation is further tightened by two families of valid
inequalities.

\paragraph{Joint cuts.} In \eqref{eq:mip}, the separated and dependent
decisions of a block are linked only through $x$. Every feasible $r$ dominates
reachability and every feasible $y$ is dominated by it, so
$y_q\le\sum_{\tau\in T_q}r^b_\tau$ is valid for $q\in\cQ_1$ whenever its block
has closure variables. Claiming a dependence then raises the reachability of the
target, and through \eqref{eq:closure} that of every state reachable from it,
including the targets of separated decisions, so a dependence costs the
separations it destroys. More generally, the term of an arc in a cut may be
replaced by the closure variable of its head; these lifted cuts are separated
at the root by a minimum cut with capacities $\min(x_{e(a)},r^b_{\mathrm{head}(a)})$.

\paragraph{Subset consistency cuts.} The decisions among three nodes cannot be
arbitrary. For $S=\{a,b,c\}$, consider the six triples with both endpoints in
$S$ and conditioning set inside $S$, and let $\cQ_S$ be those among them in $\cQ$.

\begin{lem}[Local models]\label{lem:local}
For every DAG, ADMG and LWF chain graph $G$ and every set of three nodes $S$, the
vector $(\conn_q(G))_q$ over the six triples within $S$ is one of eleven local graphical independence models $\cM_3$, the separation models of the ADMGs on three nodes.
\end{lem}

Figure~\ref{fig:local} in Appendix~\ref{app:proofs} shows the eleven models. Lemma~\ref{lem:local} is a statement about graphs, so the cuts below are
valid whatever the data and the tests. For DAGs and ADMGs it follows from the
latent projection of $G$ onto $S$, an ADMG on three nodes with the same
separations among $S$ \citep{richardson2023nested}. Chain graphs are not
closed under this operation; there the proof passes through a Gaussian
distribution that is faithful to $G$ \citep{pena2011faithfulness}, used only
as a device (Appendix~\ref{app:proofs}).
Let $\mu_q=z_q$ for $q\in\cQ_0$ and $\mu_q=1-y_q$ for $q\in\cQ_1$. At every
feasible point, $\mu_q$ is at least the mismatch $|\conn_q(G_x)-p_q|$, so for every set $S$ of three nodes and all coefficients $\lambda_q\ge0$, $q\in\cQ_S$,
\begin{equation}\label{eq:subset}
  \sum_{q\in\cQ_S}\lambda_q\mu_q\ \ge\ \min_{M\in\cM_3}\sum_{q\in\cQ_S}\lambda_q\,[M_q\ne p_q]
\end{equation}
is valid. We add \eqref{eq:subset} with $\lambda_q=w_q$ for all $\binom d3$ sets of three nodes, which states that the decisions among three nodes contribute at least
their local minimum loss, and at the root we separate the coefficients of the most violated inequality by a small linear program per set of three nodes. These inequalities express that
certain combinations of decisions are jointly impossible, which no
reachability relaxation sees; they raise the bound most under weak learning, where the decisions of a set of three nodes are a large part of all decisions
involving its nodes.

\subsection{Size}\label{sec:impl}

 The initial program has $O(d^2)$ closure inequalities per block with a separated decision and $\binom d3$ subset inequalities; cuts are generated on demand.
On the tests of our experiments, the cut encoding starts with far fewer variables but more constraints than the min-length encoding, adds a few thousand cuts and needs similar memory (Appendix~\ref{app:size}). Its advantage thus lies in the cuts and a cheaper search, not in a smaller model.
In an ablation on 200 data sets, every family of inequalities raised the
bound at the root, and the full cut encoding certified 137 fits against 108
with closure and dependence cuts alone and 55 for the min-length encoding
(Appendix~\ref{app:ablation}).

\section{Experiments}\label{sec:experiments}

We compare \GLIPcut{} with GLIP's min-length encoding, called GLIP in the following, on identical inputs:
the same test decisions, weights ($w_q=1$), warm start and time limit, with
one solver thread per fit (Gurobi 13.0.3, \citealp{gurobi13}). The warm start
is the output of PC (DAGs, chain graphs) or FCI (ADMGs) at the same level
$\alpha$, as in \citet{kook2026exact}. A fit is \emph{certified} if the
solver proves optimality within the time limit. We report solver time; the
wall time of a fit additionally contains model building and, for \GLIPcut{},
the start of a Python process (Appendix~\ref{app:setup}).

\subsection{Simulations and benchmarks}\label{sec:rerun}

On all simulation, benchmark and timing experiments of \citet{kook2026exact}, with their data, seeds and tests, we fitted both encodings (Appendix~\ref{app:setup}): linear Gaussian DAGs and ADMGs (three
latent nodes) with $d$ up to 9 under full learning and up to 12 with
$k=1,2$, $n=400$ and $10{,}000$, 30 data sets per setting; LWF chain graphs
\citep{ma2008structural} with $d$ up to 10 under full learning, $n=1{,}000$
and $100{,}000$; random subsets of at most six and eight nodes of five benchmark
networks with discrete data; and the timing comparison with ASP \citep{hyttinen2014constraint}, with $d$ up to 9 (full) and 14
($k=1$) and a 600\,s limit; all other experiments have a 300\,s limit. All tests are at $\alpha=0.001$. This gives 5{,}761 pairs of fits.

\begin{figure}[t]
  \centering
  \includegraphics[width=\textwidth]{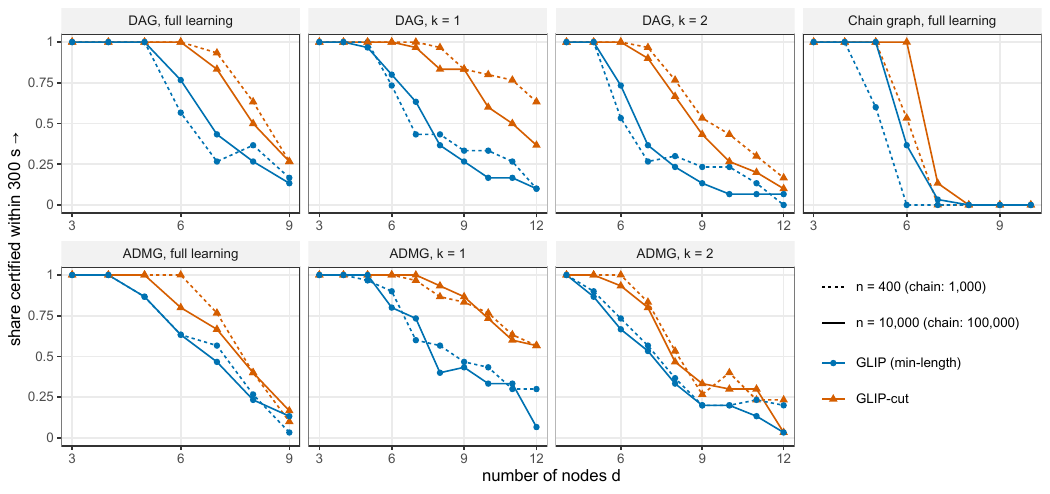}
  \caption{Share of fits certified within 300\,s by GLIP's min-length encoding
  and the cut encoding (\GLIPcut{}) on identical tests and warm starts, for the
  simulation settings of \citet{kook2026exact}: DAGs (top) and ADMGs (bottom)
  with full learning and with conditioning sets of size at most $k=1,2$,
  and chain graphs with full learning (top right). Each point is the share among 30 data sets.}
  \label{fig:rerun}
\end{figure}

\paragraph{Certification and optima.} \GLIPcut{} certified 4{,}362 of the
5{,}761 fits (0.76), GLIP 3{,}260 (0.57). Every fit certified by GLIP was also
certified by \GLIPcut{}, and in all 3{,}260 fits certified by both, the
optimal losses are equal, as Theorem~\ref{thm:exact} requires. In 290 of the
1{,}102 fits certified only by \GLIPcut{}, GLIP's best graph at the time limit
was not optimal, with a mean excess loss of 25.1 contradicted decisions. In
the 1{,}399 fits certified by neither, \GLIPcut{}'s lower bound was on average
0.28 of its incumbent's loss and GLIP's 0.03, and \GLIPcut{}'s incumbent was
better in 635 and worse in 126 fits. Figure~\ref{fig:rerun} shows the share of
certified fits per setting: \GLIPcut{} certifies at least as often as GLIP in
every setting, and the gain is largest under weak learning ($k=1$), where, with $n=400$, GLIP certifies fewer than half of the DAG fits from $d=7$ on and \GLIPcut{} most of them up to $d=12$ (with $n=10{,}000$: from $d=8$ on and up to $d=10$).

\paragraph{Time.} Most fits are easy for both encodings: the warm start is
often already optimal and is certified within milliseconds. Among the 2{,}031
fits in which the slower encoding needed at least one second, \GLIPcut{} was
faster in 92\%, with a median ratio of solver times of 8.9 (6.7 in wall time,
which includes building the model; Figure~\ref{fig:rerun-time} in
Appendix~\ref{app:rerun}). In the comparison with ASP, with eight or nine nodes under full learning, ASP \citep{hyttinen2014constraint} solved 0.15 of the fits to optimality within 600\,s, GLIP 0.44 and \GLIPcut{} 0.71; under weak learning with $d\ge8$, ASP solved 0.50, GLIP 0.56 and \GLIPcut{} 0.84   (Figure~\ref{fig:asp} in Appendix~\ref{app:rerun}).

\paragraph{Accuracy.} Since both encodings solve the same problem, they differ
in accuracy only through ties and through fits not certified by GLIP. The mean
separation error $\SEP$ (share of separation statements of the true graph that
the learned graph gets wrong, as in \citealp{kook2026exact}) of \GLIPcut{} is
between 0.006 lower and 0.002 higher than GLIP's in every simulation setting, and between
0.023 lower and 0.003 higher than that of PC or FCI
(Table~\ref{tab:accuracy} in Appendix~\ref{app:rerun}).
The exception is the benchmark subsets with eight nodes under full learning, where 0.37 of the test decisions disagree with the true graph
(chi-square tests on discrete data with up to six conditioning variables).
There, \GLIPcut{} found graphs with a lower loss than GLIP in 83 of 201 fits,
and in these fits its $\SEP$ was on average 0.10 higher; with unreliable tests, a graph that agrees better with them can be further from the true graph
(Table~\ref{tab:benchmark}).

\subsection[Scaling with weak learning]{Scaling with weak learning}\label{sec:scaling}

Since \GLIPcut{} still certified more than half of the DAG and ADMG fits
with $k=1$, $d=12$ and $n=400$ in Section~\ref{sec:rerun}, and those experiments contain
no chain graphs under weak learning, we continued these settings with the
same designs, $n=400$ and ten data sets per setting, increasing $d$ for each
encoding until it certified fewer than half of the fits
(Appendix~\ref{app:setup}).
Within 300\,s and with $k=1$, \GLIPcut{} certified half of the DAG fits
and 0.70 of the ADMG fits with 13 nodes, whereas GLIP certified 0.10 and 0.20,
and nine of ten chain-graph fits with six nodes, whereas GLIP certified none;
beyond that, certification drops quickly (Table~\ref{tab:scaling}). Without a
certificate, \GLIPcut{} still improves considerably on the PC and FCI
solutions: its graph had a lower loss than the start in 85\% of the fits it did
not certify, with a mean reduction of the loss by 32\% (GLIP: 75\% and 19\%),
and with 13 nodes its graphs agreed better with the true graph on the tested
statements than those of PC and FCI (Appendix~\ref{app:scaling}).

\begin{table}[t]
  \centering\small\setlength{\tabcolsep}{3pt}
  \caption{Scaling under weak learning ($n=400$, ten data sets, 300\,s):
  share of fits certified by GLIP and \GLIPcut{} (cut), mean relative
  reduction of the loss of the PC or FCI start, mean relative gap of
  \GLIPcut{} (zero for certified fits), and separation error on the tested statements of \GLIPcut{} and of PC or FCI. A dash: not
  run, since the encoding certified fewer than half of the fits at a smaller
  $d$. Best values in bold.}
  \label{tab:scaling}
\begin{tabular}{lrrrrrrrr}
\toprule
 & & \multicolumn{2}{c}{Certified $\uparrow$} & \multicolumn{2}{c}{Loss reduction $\uparrow$} & Gap $\downarrow$ & \multicolumn{2}{c}{$k$-$\SEP$ $\downarrow$} \\
\cmidrule(lr){3-4}\cmidrule(lr){5-6}\cmidrule(lr){7-7}\cmidrule(lr){8-9}
Setting & $d$ & GLIP & cut & GLIP & cut & cut & cut & PC/FCI \\
\midrule
DAG, $k=1$ & 13 & 0.10 & \textbf{0.50} & 0.23 & \textbf{0.48} & 0.26 & \textbf{0.15} & 0.17 \\
DAG, $k=1$ & 14 & -- & 0.30 & -- & 0.32 & 0.32 & 0.17 & 0.17 \\
ADMG, $k=1$ & 13 & 0.20 & \textbf{0.70} & 0.27 & \textbf{0.59} & 0.13 & \textbf{0.23} & 0.27 \\
ADMG, $k=1$ & 14 & -- & 0.20 & -- & 0.30 & 0.46 & \textbf{0.23} & 0.25 \\
Chain, $k=1$ & 6 & 0.00 & \textbf{0.90} & 0.29 & \textbf{0.35} & 0.02 & 0.20 & \textbf{0.17} \\
Chain, $k=1$ & 8 & -- & 0.00 & -- & 0.41 & 0.56 & 0.40 & \textbf{0.33} \\
Chain, $k=2$ & 6 & 0.00 & \textbf{0.30} & 0.17 & \textbf{0.24} & 0.19 & 0.18 & 0.18 \\
\bottomrule
\end{tabular}

\end{table}

\subsection{Production-line benchmark}\label{sec:ca}

To assess graphs of a realistic size and structure with a known true graph,
we use causalAssembly \citep{goebler2024causalassembly}, a benchmark built
on a production line for electric motors: a DAG on 98 variables, organized
in five stations, whose edges within the processes of a station come from the
physics of the line. Data are generated by distributional random forests
\citep{cevid2022distributional} fitted to each variable given its parents
and sampled along the causal order, which gives continuous, nonlinear and
non-Gaussian data that are Markov with respect to the DAG. We learn on the 16 variables of Station~3 and of Station~5 in two regimes. In the \emph{DAG
regime}, data are sampled from the DAG induced on the station, so the true
graph is a DAG, and we compare \GLIPcut{} and GLIP in DAG mode with PC. In
the \emph{ADMG regime}, data are sampled from the whole line and only the
station is observed; upstream stations act as latent confounders, the true
graph is the latent projection onto the station (Station~3: 11 directed and
15 bidirected edges; Station~5: 16 and 35), and we compare in ADMG mode with
FCI. For each station and regime we draw 30 data sets of $n=1{,}000$ and use
partial-correlation tests, which are misspecified for these data, at $\alpha=0.01$ with conditioning sets of size $k=1$ and $2$, a 300\,s limit, and
PC or FCI as warm start (Appendix~\ref{app:setup}). We report the share of
certified fits, the reduction of the loss of the warm start, and $k$-$\SEP$ on the tested statements and $\SHD$ of the CPDAG or PAG against the truth, with
their means over the 30 data sets (intervals in Appendix~\ref{app:ca}).

Table~\ref{tab:ca} shows the results for $k=1$. On Station~3, \GLIPcut{}
certified 28 of the 30 DAG fits and 22 of the 30 ADMG fits within 300\,s, with
median solver times of 12 and 60 seconds; GLIP certified 8 and 3. On
Station~5, whose true ADMG has 35 bidirected edges, \GLIPcut{} certified 5 of
the DAG fits and no ADMG fit, and GLIP none. Without a certificate,
\GLIPcut{} still reduced the loss of the warm start more than GLIP: on
Station~5 by 83\% against 60\% in the DAG regime and by 49\% against 26\% in
the ADMG regime, on average. On Station~5 the better agreement with the tests
carried over to the true graph: $k$-$\SEP$ fell from 0.15 for PC to 0.07 for
\GLIPcut{} in the DAG regime and from 0.50 for FCI to 0.40 in the ADMG regime.
On Station~3, where PC and FCI already agreed well with the truth, $k$-$\SEP$ changed by at most 0.01. $\SHD$ of the CPDAG or PAG changed little, and in
the DAG regime it was slightly higher for \GLIPcut{} than for PC (Station~3: 0.018 against 0.013). With misspecified tests, a graph that contradicts fewer tested statements need not have an equivalence class closer to the truth. With $k=2$, the number of tested statements grows from 1{,}800
to 12{,}720, and both encodings returned the warm start, or nearly so, in
almost all fits within 300\,s; each certified at most one of the 30 fits per
setting (Table~\ref{tab:ca-full} in Appendix~\ref{app:ca}).

\begin{table}[t]
  \centering\small\setlength{\tabcolsep}{4pt}
  \caption{Production-line benchmark (causalAssembly, $n=1{,}000$, 30 data sets, conditioning sets up to size $k=1$): share of fits certified within 300\,s, mean relative reduction of the loss of the PC or FCI warm start (Loss red.), mean $k$-$\SEP$ and mean $\SHD$ of the CPDAG or PAG against the true graph; --: not applicable. Intervals and $k=2$: Table~\ref{tab:ca-full}. Best values in bold.}
  \label{tab:ca}
  \begin{tabular}{lrrrr}
\toprule
& Certified $\uparrow$ & Loss red.\ $\uparrow$ & $k$-$\SEP$ $\downarrow$ & $\SHD$ $\downarrow$ \\
\midrule
\multicolumn{5}{l}{\emph{Station 3, DAG regime}} \\
\quad PC & -- & -- & \textbf{0.01} & \textbf{0.013} \\
\quad GLIP & 0.27 & 0.13 & \textbf{0.01} & 0.015 \\
\quad \GLIPcut{} & \textbf{0.93} & \textbf{0.24} & 0.02 & 0.018 \\
\multicolumn{5}{l}{\emph{Station 3, ADMG regime}} \\
\quad FCI & -- & -- & 0.19 & 0.137 \\
\quad GLIP & 0.10 & 0.14 & 0.19 & 0.136 \\
\quad \GLIPcut{} & \textbf{0.73} & \textbf{0.32} & \textbf{0.18} & \textbf{0.134} \\
\multicolumn{5}{l}{\emph{Station 5, DAG regime}} \\
\quad PC & -- & -- & 0.15 & \textbf{0.053} \\
\quad GLIP & 0.00 & 0.60 & 0.09 & 0.059 \\
\quad \GLIPcut{} & \textbf{0.17} & \textbf{0.83} & \textbf{0.07} & 0.058 \\
\multicolumn{5}{l}{\emph{Station 5, ADMG regime}} \\
\quad FCI & -- & -- & 0.50 & 0.324 \\
\quad GLIP & 0.00 & 0.26 & 0.45 & 0.317 \\
\quad \GLIPcut{} & 0.00 & \textbf{0.49} & \textbf{0.40} & \textbf{0.309} \\
\bottomrule
\end{tabular}

\end{table}

\section{Discussion}\label{sec:discussion}

The cut encoding changes how connection is linked to the edges, not the learning problem: in the experiments of Section~\ref{sec:rerun}, every optimum certified by both encodings has the same
loss, and the cut encoding certified a superset of the fits. The gain comes from the relaxation and from a cheaper search (Appendix~\ref{app:ablation}). Closure and cut inequalities are the walk and flow relaxations
of reachability, which stay informative when edges are fractional, whereas
shortest-path lengths with big-$M$ constants leave the relaxation almost
unconstrained; this is visible in the bounds at the time limit, which were on
average about a quarter of the incumbent's loss for the cut encoding and a few
percent for the min-length encoding. The same construction applies to any
separation criterion that is reachability in a finite state graph whose arcs
are enabled by single edges, since only monotonicity is used; this includes
$\mu$-separation in directed mixed graphs for time series \citep{Mogensen:2020} and, with suitable
states, other walk-based criteria.

The difficulty grows with the number of blocks $(i,C)$ with a separated
decision, each of which carries a closure system: there are at most
$d\,2^{d-1}$ blocks under full learning, but at most
$d\sum_{s\le k}\binom{d-1}{s}$ with conditioning sets of size at most $k$. This is why weak learning scales furthest
(Section~\ref{sec:scaling}) and why full learning remains hard beyond
eight or nine nodes, and for chain graphs, whose state graphs are larger,
beyond six. Where certification is out of reach, the cut encoding remains useful as an
improvement method: started from the PC or FCI graph, it returned graphs that
contradict clearly fewer test decisions in most fits, together with a bound on
how much further the loss can fall. A second source of difficulty is symmetry: the solver searches
over graphs, and all members of an equivalence class have the same loss.
Restricting the search to representatives of equivalence classes, stronger
acyclicity inequalities such as cluster inequalities
\citep{jaakkola2010learning,cussens2017bayesian}, consistency cuts on four
nodes, and primal heuristics are natural next steps.

A certificate is a statement about the loss \eqref{eq:problem}, that is,
about agreement with the test decisions, not about the true graph. Its value
is that differences between methods can be attributed to the objective rather
than to the search: when \GLIPcut{} certifies, the remaining errors are those
of the tests and the loss, and a choice of $\alpha$, weights or tests can be
assessed on its own. When it does not certify, the gap still bounds how much
better the returned graph could agree with the tests.

\section{Limitations}\label{sec:limitations}

Both encodings rely on a commercial solver (free for academic use). All
timings are single-threaded on one type of machine and depend on the solver
version; the time limits of 300 and 600\,s follow \citet{kook2026exact}.
Our experiments inherit the designs of \citet{kook2026exact}: linear Gaussian
models with partial-correlation tests and discrete benchmark networks with
chi-square tests and constant weights. The level $\alpha$ is fixed within each
experiment, but the experiments vary the sample size and the number of nodes,
and with them the power and the type I error of the tests; in applications
$\alpha$ cannot be tuned against the truth.   The size of the cut encoding grows with the
number of tested statements, since every block with a separated decision
carries its own closure system. On the production line with $k=2$, both encodings returned the warm start in almost all fits. Our only realistic benchmark with a known true graph is semi-synthetic, with a partly learned true graph.

\bibliography{refs}

\newpage
\onecolumn
\appendix

\section{Proofs}\label{app:proofs}

\begin{proof}[Proof of Lemma~\ref{lem:reach}]
Let $\omega$ be a walk $i=v_0,e_1,v_1,\dots,e_L,v_L=j$ in $G$ and let $m_l$ be
the mark of $e_l$ at $v_l$ ($\hd$ for an arrowhead, $\tl$ for a tail). We
show that $\omega$ is $m$-connecting given $C$ if and only if
$\st,(v_1,m_1),\dots,(v_L,m_L)$ is a path in $\cH_{i,C}[G]$. The first step
uses $e_1$ and has no condition, since $i$ is an endpoint and $i\notin C$; the
arc $\st\to(v_1,m_1)$ exists for every edge $e_1$ at $i$, with the arrival
mark of $e_1$ at $v_1$. For $l\ge2$, the arc from $(v_{l-1},m_{l-1})$ along
$e_l$ exists if and only if the condition at the inner node $v_{l-1}$ holds.
If $e_l$ has a tail at $v_{l-1}$ ($e_l=v_{l-1}\to v_l$), then $v_{l-1}$ is a
noncollider, and the arc requires $v_{l-1}\notin C$. If $e_l$ has an arrowhead
at $v_{l-1}$ ($e_l=v_l\to v_{l-1}$ or $e_l=v_{l-1}\leftrightarrow v_l$), then
$v_{l-1}$ is a collider if $m_{l-1}=\hd$, which requires $v_{l-1}\in C$, and
a noncollider if $m_{l-1}=\tl$, which requires $v_{l-1}\notin C$; this is the
condition $\mathrm{ok}(v_{l-1},m_{l-1})$. Hence the state sequence is a path
if and only if every inner node, including inner occurrences of $i$ or $j$,
satisfies the walk criterion. The endpoint $j$ may be reached with either
mark, so $i$ and $j$ are $m$-connected given $C$ if and only if $(j,\hd)$ or
$(j,\tl)$ is reachable. Finally, the walk form of
$m$-connection is equivalent to the path form with colliders in $\an(C)$
\citep{richardson2002ancestral,koster2002marginalizing} : a connecting path with a collider $c\notin C$
that is an ancestor of $C$ becomes a connecting walk by inserting a shortest
directed path from $c$ to $C$ and back, and conversely a connecting walk
contains a connecting path.
\end{proof}

\begin{proof}[Proof of Lemma~\ref{lem:mono}]
Every arc of the state graph is enabled by the presence of one edge, and no
arc requires the absence of an edge. If the edge set of $G$ is contained in
that of $G'$, then $\cH_{i,C}[G]$ is a subgraph of $\cH_{i,C}[G']$, so every
state reachable in the former is reachable in the latter. By
Lemma~\ref{lem:reach} (and Lemma~\ref{lem:chain} for chain graphs),
$\conn_q(G)\le\conn_q(G')$.
\end{proof}

\begin{proof}[Proof of Theorem~\ref{thm:exact}]
Fix $x\in\{0,1\}^E$ encoding $G_x\in\cG_d$. The constraints decompose into
independent blocks for $(r^b)_b$, $(z_q)_{q\in\cQ_0}$ and $(y_q)_{q\in\cQ_1}$,
so the minimum over $(r,z,y)$ is the sum of the minima of the blocks.

\emph{Separated decisions.} Let $\rho^b_\sigma=1$ if the state $\sigma$ is
reachable from $\st$ in $\cH_b[G_x]$ and $\rho^b_\sigma=0$ otherwise. If
$\st=\sigma_0,\sigma_1,\dots,\sigma_L=\sigma$ is a path in $\cH_b[G_x]$ with arcs $a_1,\dots,a_L$, then $x_{e(a_l)}=1$ for all $l$, and the closure
inequalities give $r^b_{\sigma_1}\ge1$ and inductively
$r^b_{\sigma_l}\ge r^b_{\sigma_{l-1}}\ge1$; hence $r^b\ge\rho^b$ for every
feasible $r^b$. Conversely, $\rho^b$ is feasible: an inequality with
$\rho^b_\tau=0$ has an arc into an unreachable state, so either its edge is
absent, $x_{e(a)}=0$, or its tail $\sigma$ is unreachable, $\rho^b_\sigma=0$,
and the right-hand side is at most $0$. With $z_q\ge r^b_\tau$ for $\tau\in
T_q$ and $w_q\ge0$, the minimum of $w_qz_q$ is $w_q\max_{\tau\in
T_q}\rho^b_\tau=w_q\conn_q(G_x)$ by Lemma~\ref{lem:reach} (for $w_q=0$ the
value is $0$ in any case).

\emph{Dependent decisions.} If a target of $q$ is reachable, consider a path
from $\st$ to it in $\cH_b[G_x]$. For every $S\ni\st$ with $S\cap
T_q=\emptyset$, the path leaves $S$ through some arc $a$ with $x_{e(a)}=1$,
so the right-hand side of \eqref{eq:cut} is at least $1$ and $y_q=1$ is
feasible. If no target is reachable, the set $S$ of reachable states contains
$\st$ and no target, and every arc leaving $S$ has an absent edge (otherwise
its head would be reachable), so $y_q\le0$. The minimum of $w_q(1-y_q)$ is
therefore $w_q(1-\conn_q(G_x))$.

Summing, the minimum over $(r,z,y)$ equals $\sum_{q\in\cQ_0}w_q\conn_q(G_x)+
\sum_{q\in\cQ_1}w_q(1-\conn_q(G_x))=L(G_x)$, since $|\conn_q-p_q|$ equals
$\conn_q$ for $p_q=0$ and $1-\conn_q$ for $p_q=1$. The constraints $x\in\cG_d$
restrict $x$ exactly to the encodings of graphs in the class (the two-cycle
and cycle inequalities exclude exactly the edge sets with a directed, or
partially directed, cycle), so minimizing over $x$ as well gives the optimal value
of \eqref{eq:problem}, and any optimal $x$ encodes a minimizer.
\end{proof}

\paragraph{Validity of the joint and lifted cuts.} At a feasible integer point,
$r^b\ge\rho^b$ and, by the exact lazy cuts, $y_q\le\conn_q(G_x)$. If
$y_q>0$, then $\conn_q(G_x)=1$, so some target $\tau$ is reachable and
$r^b_\tau=1$; hence $y_q\le\sum_{\tau\in T_q}r^b_\tau$. For the lifted cuts,
a connecting path leaves $S$ through an arc $a$ whose edge is present and
whose head is reachable, so both $x_{e(a)}$ and $r^b_{\mathrm{head}(a)}$ are
$1$, and replacing the term of any arc by either quantity leaves the
right-hand side at least $1$.

\begin{proof}[Proof of Lemma~\ref{lem:local}]
The ADMGs on three nodes have eleven separation models: the complete graph
(no separation), the three chains or forks with each node as the middle
($a$ and $b$ separated given $c$ only), the three colliders ($a$ and $b$
separated given $\emptyset$ only), the three graphs with a single edge and the
empty graph. This is the set $\cM_3$.

\emph{DAGs and ADMGs.} Every DAG is an ADMG. The latent projection of an ADMG
$G$ onto $S=\{a,b,c\}$ is an ADMG on $S$ in which two nodes of $S$ are
$m$-connected given a subset of $S$ if and only if they are in $G$
\citep{richardson2023nested}. Hence the six separation statements of $G$
within $S$ are those of an ADMG on three nodes, which is one of the models in
$\cM_3$.

\emph{LWF chain graphs.} The latent projection is not available, so we use a
distribution as a device. By \citet{pena2011faithfulness} there is a regular
Gaussian distribution $P$ whose conditional independences are exactly the
$c$-separations of $G$. The six separation statements within $S$ are then the
conditional independence statements of the regular Gaussian marginal $P_S$.
Let $\rho_{ab},\rho_{ac},\rho_{bc}$ be its correlations. Then $X_a\perp X_b$
if and only if $\rho_{ab}=0$, and $X_a\perp X_b\mid X_c$ if and only if
$\rho_{ab}=\rho_{ac}\rho_{bc}$. If all three correlations are nonzero, at most
one partial correlation vanishes, since two vanishing ones, say
$\rho_{ab}=\rho_{ac}\rho_{bc}$ and $\rho_{ac}=\rho_{ab}\rho_{bc}$, give
$\rho_{bc}^2=1$, which contradicts regularity; this gives four models. If
exactly one correlation vanishes, say $\rho_{ab}=0$, then the partial
correlation of $a$ and $b$ given $c$ is proportional to $-\rho_{ac}\rho_{bc}\ne0$ and the
other two partial correlations are nonzero, which gives three models; if two
vanish, one node is independent of the others, which gives three models; and
if all vanish, one model. These are the eleven models of $\cM_3$.
\end{proof}

\begin{figure}[t]
  \centering
\definecolor{tricol}{HTML}{009E73}
{\uaisizes\resizebox{\textwidth}{!}{%
\begin{tikzpicture}[>={Stealth[length=1.3mm]}, font=\scriptsize,
    mn/.style={circle, draw, fill=white, inner sep=0pt, minimum size=3.3mm, font=\scriptsize},
    grp/.style={font=\scriptsize\bfseries, anchor=south},
    sep/.style={font=\scriptsize, anchor=north, align=center, text width=3.2cm}]
\newcommand{\tri}[3]{%
  \begin{scope}[shift={(#1, 0)}]
    \node[mn] (A) at (0, 0.55) {$a$};
    \node[mn] (B) at (-0.3, 0) {$b$};
    \node[mn] (C) at (0.3, 0) {$c$};
    #2
  \end{scope}}
\tri{0.4}{\draw[->] (A) -- (B); \draw[->] (A) -- (C); \draw[->] (B) -- (C);}{}
\tri{2.0}{\draw[->] (B) -- (A); \draw[->] (A) -- (C);}{}
\tri{3.2}{\draw[->] (A) -- (B); \draw[->] (B) -- (C);}{}
\tri{4.4}{\draw[->] (A) -- (C); \draw[->] (C) -- (B);}{}
\tri{6.0}{\draw[->] (B) -- (A); \draw[->] (C) -- (A);}{}
\tri{7.2}{\draw[->] (A) -- (B); \draw[->] (C) -- (B);}{}
\tri{8.4}{\draw[->] (A) -- (C); \draw[->] (B) -- (C);}{}
\tri{10.0}{\draw[->] (B) -- (C);}{}
\tri{11.2}{\draw[->] (A) -- (C);}{}
\tri{12.4}{\draw[->] (A) -- (B);}{}
\tri{14.0}{}{}
\node[grp] at (0.4, 0.8) {complete (1)};
\node[grp] at (3.2, 0.8) {chain or fork (3)};
\node[grp] at (7.2, 0.8) {collider (3)};
\node[grp] at (11.2, 0.8) {one edge (3)};
\node[grp] at (14.0, 0.8) {empty (1)};
\node[sep, text width=1.5cm] at (0.4, -0.25) {no separation};
\node[sep] at (3.2, -0.25) {the outer nodes are separated given the middle one only};
\node[sep] at (7.2, -0.25) {the outer nodes are separated given $\emptyset$ only};
\node[sep] at (11.2, -0.25) {the third node is separated from both, given anything};
\node[sep, text width=1.5cm] at (14.0, -0.25) {all separated};
\foreach \x in {1.2, 5.2, 9.2, 13.2} \draw[black!20] (\x, -0.95) -- (\x, 1.1);
\node[draw=tricol, fill=tricol!7, rounded corners=2pt, align=left, inner sep=4pt,
      anchor=north, text width=13.6cm, font=\scriptsize] at (7.2, -1.2)
  {\textbf{Subset consistency cut.} Every graph matches one of these models on any three
   nodes, so if the decisions within $S=\{a,b,c\}$ match none of them, every graph contradicts
   at least one of these decisions. For example, the decisions $a\perp b$, $a\perp b\mid c$,
   $a\not\perp c$ and $b\not\perp c$ match no model. The subset cut adds this to the
   relaxation: the decisions within $S$ cost at least as much as for the best-matching
   model, even when the edges are fractional.};
\end{tikzpicture}}}
  \caption{ The eleven local graphical independence models $\cM_3$ of Lemma~\ref{lem:local}: the separation models of the ADMGs on three nodes $\{a,b,c\}$, one graph per model. The separations of every DAG, ADMG and LWF chain graph among any three of its nodes form one of these models.}
  \label{fig:local}
\end{figure}

\section{State graph for chain graphs}\label{app:chain}

LWF chain graphs have directed and undirected edges and no partially directed
cycles. A \emph{route} is a walk; a \emph{section} of a route is a maximal
subroute of undirected edges (possibly a single node), and a section is a
\emph{collider section} if the edges of the route immediately before and after
it both have an arrowhead at the section. A route is active given $C$ if every
collider section contains a node of $C$ and every other section contains no
node of $C$; $i$ and $j$ are $c$-separated given $C$ if no route between them
is active \citep{studeny1998chain}. This criterion is equivalent to separation
in the moral graph of the smallest anterior set containing $i$, $j$ and $C$
\citep{lauritzen1996graphical,studeny1998chain}, which GLIP uses.

\begin{definition}[State graph for $c$-connection]\label{def:chain-states}
For $i\notin C$, the states are $(v,\tl)$ for $v\notin C$, meaning that the
current section was entered with a tail at it (or is the section of $i$) and
contains no node of $C$, and $(v,\hd,\beta)$ for all $v$, $\beta\in\{0,1\}$,
meaning that the current section was entered with an arrowhead at it and
$\beta=1$ if and only if it contains a node of $C$ (states $(v,\hd,0)$ with
$v\in C$ are omitted). The source is $\st=(i,\tl)$. From a state at $v$ with
indicator $\beta$ ($\beta=0$ for states $(v,\tl)$), the arcs are, for every $w\ne
v$ with $\gamma=[w\in C]$:
\begin{itemize}
  \item along $v\to w$ (leaving the section with a tail, so it is not a
  collider section), if $\beta=0$: to $(w,\hd,\gamma)$;
  \item along $w\to v$ (leaving with an arrowhead at the section), if
  $w\notin C$, and the section was entered with a tail or $\beta=1$: to
  $(w,\tl)$;
  \item along $v-w$ (staying in the section): from $(v,\tl)$ to $(w,\tl)$ if
  $w\notin C$; from $(v,\hd,\beta)$ to $(w,\hd,\max(\beta,\gamma))$.
\end{itemize}
The targets are $(j,\tl)$ and $(j,\hd,0)$.
\end{definition}

A section entered with a tail cannot be a collider section, so it must avoid
$C$; this is why states $(v,\tl)$ exist only for $v\notin C$ and undirected
moves into $C$ are not allowed from them. A section entered with an arrowhead
is a collider section if and only if it is left with an arrowhead, which then
requires a node of $C$ ($\beta=1$); if it is left with a tail it is not a
collider section and must avoid $C$ ($\beta=0$). The last section, which
contains $j$, is not a collider section, so it must avoid $C$. Leaving a
section along $w\to v$ enters the next section at $w$ with a tail at $w$; the
new section then consists of $w$ so far, which must not be in $C$.

\begin{lem}\label{lem:chain}
For an LWF chain graph $G$ and $q=(i,j,C)$, $\conn_q(G)=1$ if and only if a
target is reachable from $\st$ in the state graph of
Definition~\ref{def:chain-states} restricted to the edges of $G$.
\end{lem}

\begin{proof}
As for Lemma~\ref{lem:reach}, a route corresponds to a state sequence in which
the state records, for the current node, how the current section was entered
and whether it has met $C$. By induction along the route, the state sequence
is a path if and only if every section completed so far satisfies the
criterion (collider sections contain a node of $C$, the others none) and the
current section is still admissible (if entered with a tail, it avoids $C$).
At the end, the last section must avoid $C$, which the targets encode.
\end{proof}

The state graph has at most $3d$ states and $O(d^2)$ arcs, and every arc is
enabled by one edge.

\section{Implementation details}\label{app:impl}

\paragraph{Software.} The cut encoding is implemented in the R package
\texttt{glip} as an alternative to the min-length encodings
(\texttt{learn\_graph(..., encoding = "cuts")}), with the separation routines
in Python using gurobipy, since the R interface of Gurobi has no callbacks
\citep{gurobi13}.

\paragraph{Validation.} We tested the implementation against GLIP's separation oracles. The state graphs of Definitions~\ref{def:states} and~\ref{def:chain-states} gave the same connections as these oracles on 10{,}500 triples of 120 random ADMGs with three to six nodes, on 92{,}290 ordered triples of all DAGs with two to four nodes and random DAGs with five to seven nodes, on 147{,}552 ordered triples of all chain graphs with two to four nodes and random chain graphs with five to seven nodes, and on 263{,}064 triples of 3{,}981 cyclic graphs. The restrictions to three nodes of the separation models of these graphs (14{,}549 in total) were all among the eleven models of Lemma~\ref{lem:local}. End to end, every
configuration of the cut encoding returned the brute-force optimum over all
graphs of the class on three and four nodes for 60 random perturbed and
restricted sets of tests per class, with random weights and warm starts (360
solves per class). Every graph returned by the cut encoding is rescored with
the separation oracle; the reported objective is this oracle loss.

\paragraph{Solver configuration.} Dependent decisions use one static cut
($S=\{\st\}$), exact lazy cuts at integer solutions and minimum-cut user cuts
at the root; joint cuts and the lifted root cuts are on; subset consistency
cuts are added statically for all sets of three nodes and separated at the root by the
linear program over $\lambda$ for at most 50 rounds. Each triple uses its endpoint with the larger index as the source. Gurobi
parameters are left at their defaults apart from the time limit, one thread,
and an absolute and relative gap of zero.

\paragraph{Background knowledge and cyclic classes.} Forbidden and required
edges are bounds on the edge variables, forbidden ancestral relations are
closure inequalities over the directed edges with the target fixed to zero,
and required ancestral relations are unit flows; general linear constraints
on the edge variables are added as linear constraints, and an edge penalty is a linear term.
None of the cuts uses the knowledge, and each is valid for every graph of the
class, so they remain valid on the restricted feasible set. The cyclic classes
of GLIP, directed graphs and directed mixed graphs under $d$- and
$m$-separation, use the state graphs of Definition~\ref{def:states} without
acyclicity constraints, since the walk criterion is the same for cyclic graphs.

\section{Size of the encodings}\label{app:size}

We counted the models of both encodings on the tests of the experiments in
Section~\ref{sec:experiments} (DAGs and ADMGs from the simulations with $n=400$
and the scaling experiment, chain graphs from the simulations and the scaling experiment, including data sets of the scaling design at larger $d$ than reported in Table~\ref{tab:scaling}; Table~\ref{tab:size}). For the min-length encoding we counted the
variables and constraints of the model handed to the solver. Its size does not depend on the test decisions. Per tested statement it has between $3d$ and $7d$ variables (at most $4d$ except for ADMGs under full learning) and about as many linear constraints, plus general
(minimum) constraints, so it grows as $d\,|\cQ|$, from $d^4$ under $k=1$ to
$d^3 2^d$ under full learning. For the cut encoding we counted the model
at the start of the solve on three data sets per setting and the cuts added
during a solve of at most 60\,s (lazy cuts at integer solutions, minimum
cuts and lifted cuts at the root, cycle inequalities and subset consistency
cuts from the linear program). Its size depends on the decisions, since only
blocks with a separated decision carry closure inequalities.

The cut encoding has between 3 and 18 times fewer variables than the
min-length encoding, since it has no length or auxiliary variables, but more
constraints: 1.5 to 2.3 times as many for DAGs and ADMGs, and up to 3.4 times
as many for chain graphs, whose state graphs are larger (fewer only for chain
graphs with five nodes). Almost all of them are closure inequalities: a block with a
separated decision carries one inequality per arc of its state graph, $O(d^2)$
in total, and most decisions under weak learning are separations (87\% for
DAGs with $k=1$ and 24 nodes). The number of cuts added during the solve is
small against the static model, at most about 11{,}000 (median over the three data sets of a setting). The peak
memory of the solver is similar for both encodings: in the scaling
experiment with $k=1$ and 13 nodes, the median was 0.70\,GB for the
min-length and 0.60\,GB for the cut encoding for DAGs, and 0.69 and
0.54\,GB for ADMGs. The two encodings thus have models of comparable size,
and the cut encoding is not faster because its model is smaller: with the root and subset cuts its bound is higher (Section~\ref{sec:strength}) and its nodes are cheap, so that far fewer nodes
of the branch-and-bound tree are needed to close the gap (Appendix~\ref{app:ablation}).

\begin{table}[H]
  \centering\small
  \caption{Size of the encodings on the tests of the experiments: number of
  tested statements, variables and linear constraints (Var., Constr.; in thousands) of the min-length encoding and of the cut encoding at the start of the solve, cuts added by the cut encoding (count) during a solve of at most 60\,s, and the number of the three data sets it certified within this time (Cert.); all other columns are medians over the three data sets. The table shows a selection of the counted settings; the ratios and the maximum number of cuts given in the text refer to all of them.}
  \label{tab:size}
  \begin{tabular}{llrrrrrrrr}
\toprule
 & & & & \multicolumn{2}{c}{Min-length} & \multicolumn{4}{c}{Cut encoding} \\
\cmidrule(lr){5-6}\cmidrule(lr){7-10}
Class & $k$ & $d$ & Tests & Var. & Constr. & Var. & Constr. & Cuts added & Cert. \\
\midrule
\multirow{8}{*}{DAG} & \multirow{4}{*}{1} & 8 & 196 & 6.0 & 6.1 & 1.1 & 9.8 & 198 & 3/3 \\
 &  & 12 & 726 & 33.4 & 34.0 & 4.0 & 53.6 & 365 & 3/3 \\
 &  & 16 & 1{,}800 & 111.0 & 112.7 & 9.7 & 176.3 & 1{,}866 & 1/3 \\
 &  & 24 & 6{,}348 & 593.2 & 599.2 & 33.3 & 926.6 & 3{,}323 & 0/3 \\
 & \multirow{2}{*}{2} & 8 & 616 & 16.7 & 17.1 & 3.8 & 31.8 & 674 & 2/3 \\
 &  & 12 & 3{,}696 & 155.9 & 158.9 & 21.2 & 281.7 & 3{,}432 & 0/3 \\
 & \multirow{2}{*}{$d-2$} & 7 & 672 & 14.7 & 14.9 & 4.7 & 31.3 & 873 & 3/3 \\
 &  & 9 & 4{,}608 & 125.1 & 127.5 & 34.7 & 293.9 & 4{,}045 & 0/3 \\
\midrule
\multirow{8}{*}{ADMG} & \multirow{4}{*}{1} & 8 & 196 & 6.6 & 6.8 & 1.2 & 13.2 & 453 & 3/3 \\
 &  & 12 & 726 & 35.3 & 36.1 & 4.1 & 72.4 & 3{,}133 & 1/3 \\
 &  & 16 & 1{,}800 & 115.5 & 117.5 & 9.8 & 237.2 & 3{,}241 & 0/3 \\
 &  & 24 & 6{,}348 & 607.8 & 614.7 & 33.6 & 1{,}243.4 & 1{,}217 & 0/3 \\
 & \multirow{2}{*}{2} & 8 & 616 & 20.6 & 21.1 & 3.8 & 44.2 & 2{,}447 & 1/3 \\
 &  & 12 & 3{,}696 & 178.5 & 181.6 & 21.2 & 384.4 & 8{,}386 & 0/3 \\
 & \multirow{2}{*}{$d-2$} & 7 & 672 & 28.2 & 28.5 & 4.9 & 47.1 & 792 & 2/3 \\
 &  & 9 & 4{,}608 & 276.8 & 279.3 & 35.4 & 437.3 & 5{,}898 & 0/3 \\
\midrule
\multirow{6}{*}{Chain} & \multirow{2}{*}{1} & 8 & 196 & 6.7 & 6.8 & 1.3 & 15.3 & 4{,}898 & 0/3 \\
 &  & 16 & 1{,}800 & 116.9 & 118.5 & 12.9 & 366.7 & 6{,}056 & 0/3 \\
 & \multirow{2}{*}{2} & 8 & 616 & 17.4 & 17.8 & 3.8 & 46.3 & 7{,}989 & 0/3 \\
 &  & 12 & 3{,}696 & 158.4 & 161.2 & 23.9 & 478.3 & 7{,}631 & 0/3 \\
 & \multirow{2}{*}{$d-2$} & 8 & 1{,}792 & 44.5 & 45.2 & 8.8 & 92.7 & 7{,}292 & 0/3 \\
 &  & 10 & 11{,}520 & 346.7 & 353.1 & 64.0 & 884.5 & 5{,}297 & 0/3 \\
\bottomrule
\end{tabular}

\end{table}

\section{Experimental setup}\label{app:setup}

\paragraph{Computation.} Every fit uses one Gurobi thread (Gurobi 13.0.3 from
R for the min-length encoding, gurobipy 13.0.3 for the cut encoding) and the
same warm start. Both encodings set start values for all their variables,
computed from the warm-start graph, and the min-length encoding additionally
uses the adjacencies of the PC or FCI output as hints for the edge variables. A
fit is certified if the solver status is optimal, or if the objective reached
a known lower bound of zero (timing comparison only, as in
\citealp{kook2026exact}). Since the losses are integers, Gurobi's default
relative gap tolerance of $10^{-4}$, used by the min-length encoding, also
certifies exact optimality for losses below $10^4$; the cut encoding uses a
gap of zero. Solver time is the time reported by Gurobi; wall time
additionally contains building the model (for the min-length encoding, reading
the constraint matrix from a cache that was built beforehand) and, for the
cut encoding, starting a Python process and exchanging the input and output.
Computing the tests and the warm start is excluded from both.

\paragraph{Simulated DAGs and ADMGs.} As in \citet{kook2026exact}: DAGs from
an Erd\H{o}s--R\'enyi model with expected degree two (\texttt{pcalg::randDAG})
and linear Gaussian structural equations with edge weights uniform on $[0,1]$
and error variances $0.5+\chi^2_2$; ADMGs as the latent projection of such a
DAG on $d+3$ nodes onto $d$ randomly chosen nodes. Tests are partial
correlation tests (\texttt{gaussCItest}) at $\alpha=0.001$, with conditioning
sets of size at most $k=d-2$ (full) for $d=3,\dots,9$ and $k=1,2$ for $d=3,\dots,12$ ($k=2$ from $d=4$; at $d=3$ the runs with $k=2$ coincide with $k=1$ and are counted with it, so Table~\ref{tab:accuracy} has 660 data sets with $k=1$ and 540 with $k=2$); $n=400$ and $10{,}000$; 30 data sets per setting. Warm starts
are PC (DAGs) and FCI (ADMGs) at the same level computed from the sample
correlation matrix.

\paragraph{Chain graphs.} LWF chain graphs from the generator of
\citet{ma2008structural} with expected degree four, chain components of size
two and edge probability $0.8$, Gaussian data, $d=3,\dots,10$, $n=1{,}000$ and
$100{,}000$, full learning, 30 data sets; warm start PC on the same tests.

\paragraph{Benchmark networks.} Discrete data ($n=10{,}000$) from the
networks alarm, asia, child, hepar2 and sachs \citep{pkg:bnlearn}; random
subsets of at most $d_{\max}=6$ and $8$ nodes (at most 50 per network), the true graph
being the latent projection onto the subset; chi-square tests at
$\alpha=0.001$ with $k=1$, $2$ and $d-2$; warm start FCI.

\paragraph{Timing comparison.} The data and tests of the comparison with
ASP in \citet{kook2026exact}: DAGs and ADMGs with $n=10{,}000$,
full learning for $d=3,\dots,9$ and $k=1$ for $d=3,\dots,14$, 20 data
sets, a 600\,s limit for GLIP and for ASP, which solves an answer set program with clingo \citep{hyttinen2014constraint};
ASP's time is the time of the clingo  call, including grounding.

\paragraph{Scaling experiment.} The DAG, ADMG and chain-graph designs above
with $n=400$ and ten data sets per setting: DAGs and ADMGs with $k=1$ for
$d=13,14,16,18,20,22,24$, chain graphs with $k=1$ for $d=6,8,\dots,20$ and
with $k=2$ for $d=6,7,8,9,10,12,14,16$. Each encoding is run for increasing
$d$ until fewer than half of the fits of a setting are certified; larger
$d$ are then not run for that encoding. Since the true separation model on all
conditioning sets cannot be computed for large $d$, accuracy is measured on the
tested statements only ($k$-$\SEP$). Memory is the peak memory reported by
Gurobi, with a limit of 16\,GB per fit. Since five fits ran in parallel, a
few fits at a larger $d$ started before the smaller $d$ of their setting had
finished; Table~\ref{tab:scaling} shows only settings with all ten fits.

\paragraph{Production-line benchmark.} causalAssembly 1.2.1
\citep{goebler2024causalassembly}: ground-truth DAG on 98 variables (485
edges) and the semi-synthetic data set of the package (15{,}581 rows) to
which the generators are fitted. For each node with parents, a distributional
random forest \citep{cevid2022distributional} with the package's settings
(2{,}000 trees, minimum node size 15, splitting rule FourierMMD) is fitted to
the node given its parents, and a sample draws a training value with the
forest's weights; nodes without parents are drawn by a smoothed bootstrap
(Gaussian kernel, Scott's bandwidth). We reimplemented the package's sampler
with the R package \texttt{drf}, since the original draws row by row; on
Station~3, two-sample Kolmogorov--Smirnov tests did not reject equality of
the marginals of our and the package's samples for any of the 16 variables
at level 0.01, and correlations differed by at most 0.11. In the DAG regime
the forests are fitted on the DAG induced on the station; in the ADMG regime
on the DAG induced on the station and its ancestors (45 nodes for Station~3,
81 for Station~5), which gives the same distribution of the station as
sampling the whole line. Data are standardized; tests, warm starts and
limits are as in Section~\ref{sec:ca}. $k$-$\SEP$ is computed from the
separations of each method's graph on the tested statements (all members of
an equivalence class have the same separations), and $\SHD$ as the share
of entries of the adjacency matrices of the CPDAGs (DAG regime) or PAGs
(ADMG regime) that differ.

\section{Additional results of the simulations and benchmarks}\label{app:rerun}

\begin{figure}[H]
  \centering
  \includegraphics[width=\textwidth]{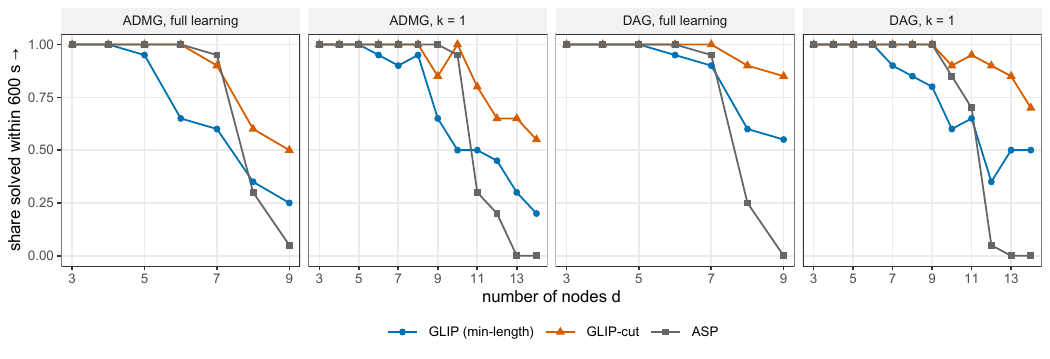}
  \caption{Share of fits solved to optimality within 600\,s (GLIP and \GLIPcut{}: certified; ASP: optimality proved by clingo) by GLIP (min-length), \GLIPcut{} and ASP \citep{hyttinen2014constraint} on the data and tests of the timing comparison of \citet{kook2026exact} ($n=10{,}000$,
  20 data sets per setting), by class, conditioning and number of nodes. }
  \label{fig:asp}
\end{figure}

\paragraph{Comparison with ASP.}
Figure~\ref{fig:asp} shows the share of fits solved to optimality within
600\,s on the data and tests of the timing comparison of \citet{kook2026exact}. With eight or more nodes, \GLIPcut{} solved at least as
many fits as ASP in every setting except ADMGs with $k=1$ and nine nodes
(0.85 against 1.00). Under full learning with nine nodes, \GLIPcut{} solved
0.85 of the DAG and 0.50 of the ADMG fits, ASP 0.00 and 0.05; with $k=1$
and 14 nodes, \GLIPcut{} solved 0.70 and 0.55, ASP none.

\begin{figure}[H]
  \centering
  \includegraphics[width=\textwidth]{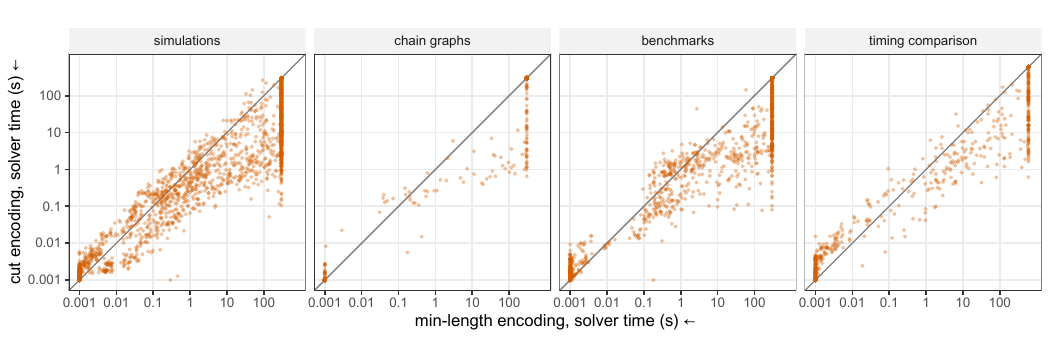}
  \caption{Solver times of the min-length (x axis) and the cut encoding (y axis) on the same fits, pooled within each experiment over all its settings: graph classes, sample sizes, numbers of nodes $d$ ($d=3$ to 12 in the simulations, 3 to 10 for chain graphs, 6 and 8 in the benchmarks, 3 to 14 in the timing comparison) and conditioning (full learning, $k=1$ and $k=2$; chain graphs only full learning, the timing comparison full learning and $k=1$). Log scales; times below 1\,ms are shown at 1\,ms; the time limit is 300\,s (600\,s in the timing comparison). Points below the diagonal are faster with the cut encoding. Arrows point to better values.}
  \label{fig:rerun-time}
\end{figure}

\begin{table}[H]
  \centering\small
  \caption{Separation error $\SEP$ of the min-length encoding (GLIP), the cut
  encoding (\GLIPcut{}) and PC (DAGs, chain graphs) or FCI (ADMGs) on the
  simulated data sets of Section~\ref{sec:rerun}, pooled over $d$ and $n$, and paired
  differences of \GLIPcut{} (mean and standard error over data sets; negative
  values favor \GLIPcut{}). Best values in bold.}
  \label{tab:accuracy}
\begin{tabular}{llrrrrrr}
\toprule
Class & Cond. & Data sets & \multicolumn{3}{c}{Mean $\SEP$ $\downarrow$} & \multicolumn{2}{c}{Paired difference of \GLIPcut{} $\downarrow$} \\
\cmidrule(lr){4-6}\cmidrule(lr){7-8}
 & & & GLIP & \GLIPcut{} & PC/FCI & to GLIP & to PC/FCI \\
\midrule
\multirow{3}{*}{DAG} & full & 420 & \textbf{0.127} & 0.128 & 0.134 & $0.002$ (0.002) & $-0.006$ (0.004) \\
 & $k=1$ & 660 & 0.130 & \textbf{0.126} & 0.137 & $-0.004$ (0.002) & $-0.011$ (0.003) \\
 & $k=2$ & 540 & 0.142 & 0.144 & \textbf{0.141} & $0.002$ (0.002) & $0.003$ (0.003) \\
\midrule
\multirow{3}{*}{ADMG} & full & 420 & 0.159 & \textbf{0.157} & 0.162 & $-0.001$ (0.002) & $-0.004$ (0.003) \\
 & $k=1$ & 660 & 0.148 & \textbf{0.142} & 0.165 & $-0.006$ (0.001) & $-0.023$ (0.002) \\
 & $k=2$ & 540 & 0.160 & \textbf{0.157} & 0.167 & $-0.004$ (0.002) & $-0.011$ (0.002) \\
\midrule
Chain & full & 480 & \textbf{0.044} & 0.045 & 0.065 & $0.001$ (0.001) & $-0.020$ (0.002) \\
\bottomrule
\end{tabular}

\end{table}

\begin{table}[H]
  \centering\small
  \caption{Benchmark subsets with at most $d_{\max}$ nodes of five networks
  (ADMGs, discrete data, chi-square tests): share of fits certified within
  300\,s and mean separation error, with FCI for comparison. $k$ is the largest size of a conditioning set ($d-2$: full learning on the $d$ nodes of the subset). Best values in bold.}
  \label{tab:benchmark}
\begin{tabular}{rlrrrrrr}
\toprule
$d_{\max}$ & $k$ & Fits & \multicolumn{2}{c}{Share certified $\uparrow$} & \multicolumn{3}{c}{Mean $\SEP$ $\downarrow$} \\
\cmidrule(lr){4-5}\cmidrule(lr){6-8}
 & & & GLIP & \GLIPcut{} & GLIP & \GLIPcut{} & FCI \\
\midrule
6 & 1 & 226 & 0.788 & \textbf{1.000} & \textbf{0.233} & \textbf{0.233} & 0.271 \\
6 & 2 & 226 & 0.637 & \textbf{0.947} & \textbf{0.263} & 0.264 & 0.271 \\
6 & $d-2$ & 226 & 0.562 & \textbf{0.934} & 0.286 & 0.284 & \textbf{0.271} \\
8 & 1 & 201 & 0.597 & \textbf{0.781} & \textbf{0.261} & \textbf{0.261} & 0.310 \\
8 & 2 & 201 & 0.358 & \textbf{0.502} & 0.310 & \textbf{0.301} & 0.310 \\
8 & $d-2$ & 201 & 0.189 & \textbf{0.274} & 0.345 & 0.389 & \textbf{0.310} \\
\bottomrule
\end{tabular}

\end{table}

\section{Additional results of the scaling experiment}\label{app:scaling}

With 14 nodes and $k=1$, \GLIPcut{} certified 0.30 of the DAG and 0.20 of the
ADMG fits. For chain graphs with $k=1$ and six nodes, its median solver time
was 40\,s. With 13 nodes, \GLIPcut{} reduced the loss of the start by
about half for DAGs and ADMGs, and its graphs agreed with the true graph on
the tested statements better than those of PC and FCI ($k$-$\SEP$ 0.15 against
0.17 for DAGs, 0.23 against 0.27 for ADMGs). For chain graphs the improved fit
to the tests did not carry over to the true graph ($k$-$\SEP$ 0.20 against 0.17
with six nodes), presumably because at $n=400$ the tests contradict many statements of the dense
true chain graphs, as on the benchmark subsets in Section~\ref{sec:rerun}. The
peak memory of a solve was at most 1.3\,GB.

\section{Ablation and solver progress}\label{app:ablation}

To see which parts of the cut encoding matter, we solved existing data sets of
the simulations ($n=400$; chain graphs with full learning $n=1{,}000$) and
of the scaling experiment with GLIP and with four configurations of
\GLIPcut{} that add the families of inequalities step by step:
(a) closure inequalities and dependence cuts only, that is, one static cut per
dependent decision and exact cuts at integer solutions; (b) in addition
minimum cuts at the root; (c) in addition joint and lifted cuts; (d) in
addition subset consistency cuts, the default used in all other experiments.
The settings are DAGs and ADMGs with $k=1$ ($d=10, 12$), $k=2$ ($d=10$) and full learning ($d=7$), with 20 data sets each, and chain graphs with six nodes
under full learning (20 data sets) and with $k=1$ and $k=2$ (ten data
sets each), 200 data sets in total; warm starts, test level and the 300\,s limit are as in
Section~\ref{sec:rerun}. From the solver log of each fit we read the bound at
the end of the root node, after the root cuts, and the incumbent and the bound
over time.

The root bound is reported relative to the best loss found for the data set
by any of the five fits; the 17 data sets with best loss zero are left out
of this ratio.

Table~\ref{tab:ablation} shows the results. Of the 200 fits, GLIP certified
55 and the configurations (a) to (d) 108, 112, 121 and 137. Configuration
(a) certified at least as many fits as GLIP in every setting, although its
root bound was never higher than GLIP's (0.00 to 0.24 of the best loss,
against 0.03 to 0.25); for chain graphs with $k=1$ it alone raised the
certified share from 0.00 to 0.90. Each further family raised the mean root
bound in every setting. The subset consistency cuts gave the largest step:
with $k=1$, the root bound rose from 0.06--0.32 of the best loss with (c) to 0.41--0.71 with (d), and the median solver time fell, for example from
271\,s to 79\,s for DAGs with 12 nodes and from 277\,s to 38\,s for ADMGs
with ten nodes. Joint and lifted cuts mattered most for chain graphs with
$k=2$ (certified share 0.00 with (b), 0.40 with (c)). Under full learning, root minimum cuts and joint cuts changed the certified share by at most two fits (DAGs: 1.00 with (a), 0.95 with (b); chain graphs: 0.45 with (b), 0.55 with (c)), and for chain graphs (d) certified one fit fewer than (c).

On the 55 data sets that both GLIP and \GLIPcut{} (d) certified, GLIP
explored 1{,}672 nodes of the branch-and-bound tree on average (at most
21{,}231), configuration (a) 113 (at most 2{,}538) and (d) 12 (at most 115).

\begin{figure}[H]
  \centering
  \includegraphics[width=\textwidth]{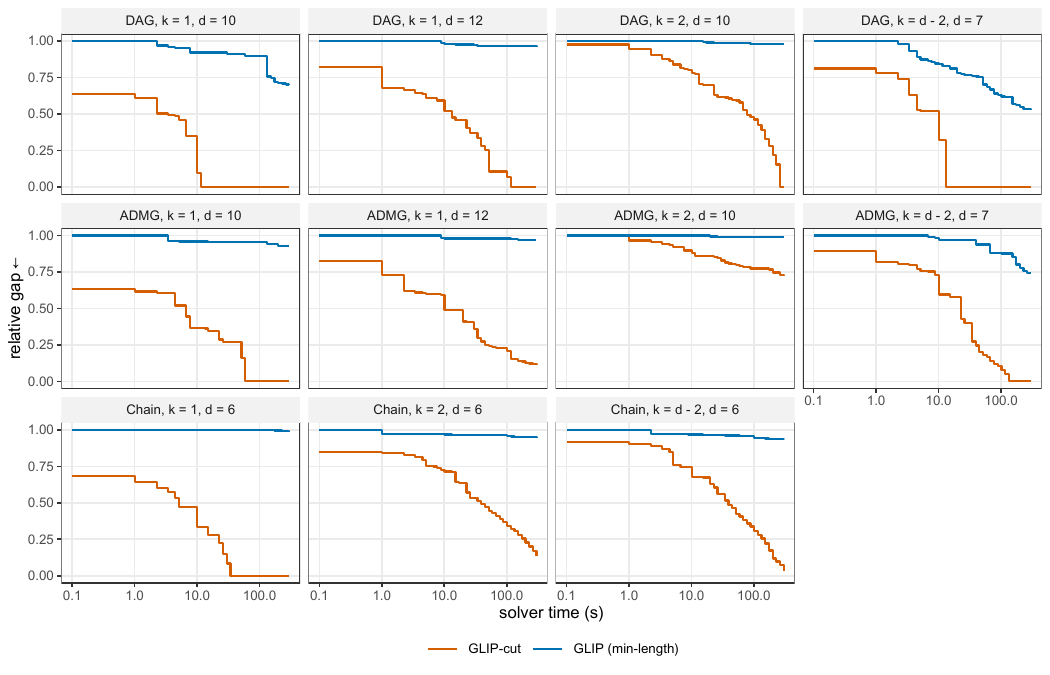}
  \caption{Relative gap between incumbent and bound (incumbent loss minus bound, divided by the incumbent loss) over solver time (log scale) for GLIP (min-length) and \GLIPcut{} (default configuration (d)), median over the data sets of each setting of Table~\ref{tab:ablation}; certified fits have gap zero from the time of the
  certificate on.}
  \label{fig:anytime}
\end{figure}

Figure~\ref{fig:anytime} shows the relative gap over time. In every setting,
the median gap of \GLIPcut{} was at most that of GLIP at all times. After
300\,s, the median gap of GLIP was between 0.53 and 0.99, while that of
\GLIPcut{} was zero in seven of the eleven settings and at most 0.13 in all
but one (ADMGs with $k=2$, 0.73).

We read this as follows. With closure and dependence cuts alone, the cut
encoding gains mostly in the search: its nodes are cheap and exact cuts at
integer solutions close the gap without a better initial bound. The cuts at
the root, and above all the subset consistency cuts, then strengthen the
relaxation itself, which shortens the proofs most where the min-length
encoding has a bound near zero for the whole solve.

\begin{table}[H]
  \centering\small\setlength{\tabcolsep}{4pt}
  \caption{Ablation: share of fits certified within 300\,s and mean bound at
  the end of the root node relative to the best loss found for the data set,
  for GLIP (min-length) and \GLIPcut{} with the families added step by step
  (a: closure and dependence cuts; b: + root minimum cuts; c: + joint and
  lifted cuts; d: + subset consistency cuts, the default). Best values in bold.}
  \label{tab:ablation}
  \begin{tabular}{llr*{5}{r}*{5}{r}}
\toprule
 & & & \multicolumn{5}{c}{Share certified $\uparrow$} & \multicolumn{5}{c}{Root bound / best loss $\uparrow$} \\
\cmidrule(lr){4-8}\cmidrule(lr){9-13}
Class & $k$ & $d$ & GLIP & (a) & (b) & (c) & (d) & GLIP & (a) & (b) & (c) & (d) \\
\midrule
\multirow{4}{*}{DAG} & \multirow{2}{*}{1} & 10 & 0.40 & 0.75 & 0.80 & 0.80 & \textbf{0.90} & 0.25 & 0.18 & 0.28 & 0.32 & \textbf{0.65} \\
 &  & 12 & 0.10 & 0.35 & 0.40 & 0.50 & \textbf{0.70} & 0.09 & 0.06 & 0.18 & 0.27 & \textbf{0.61} \\
 & 2 & 10 & 0.30 & 0.35 & 0.50 & 0.50 & \textbf{0.55} & 0.18 & 0.09 & 0.27 & 0.33 & \textbf{0.41} \\
 & $d-2$ & 7 & 0.40 & \textbf{1.00} & 0.95 & 0.95 & \textbf{1.00} & 0.24 & 0.24 & 0.32 & 0.38 & \textbf{0.44} \\
\midrule
\multirow{4}{*}{ADMG} & \multirow{2}{*}{1} & 10 & 0.40 & 0.45 & 0.45 & 0.50 & \textbf{0.85} & 0.09 & 0.04 & 0.11 & 0.24 & \textbf{0.71} \\
 &  & 12 & 0.40 & 0.50 & 0.50 & 0.50 & \textbf{0.60} & 0.06 & 0.02 & 0.08 & 0.15 & \textbf{0.68} \\
 & 2 & 10 & 0.20 & \textbf{0.35} & \textbf{0.35} & \textbf{0.35} & \textbf{0.35} & 0.05 & 0.05 & 0.12 & 0.16 & \textbf{0.25} \\
 & $d-2$ & 7 & 0.55 & \textbf{0.75} & \textbf{0.75} & \textbf{0.75} & \textbf{0.75} & 0.10 & 0.04 & 0.11 & 0.14 & \textbf{0.21} \\
\midrule
\multirow{3}{*}{Chain} & 1 & 6 & 0.00 & \textbf{0.90} & \textbf{0.90} & \textbf{0.90} & \textbf{0.90} & 0.03 & 0.00 & 0.01 & 0.06 & \textbf{0.41} \\
 & 2 & 6 & 0.00 & 0.00 & 0.00 & \textbf{0.40} & \textbf{0.40} & 0.04 & 0.02 & 0.03 & 0.09 & \textbf{0.20} \\
 & $d-2$ & 6 & 0.00 & 0.45 & 0.45 & \textbf{0.55} & 0.50 & 0.04 & 0.02 & 0.03 & 0.08 & \textbf{0.14} \\
\bottomrule
\end{tabular}

\end{table}

\section{Additional results of the production-line benchmark}\label{app:ca}

Table~\ref{tab:ca-full} extends Table~\ref{tab:ca} by 95\% intervals over the 30 data sets (Wilson intervals for the share certified, $t$ intervals for the
other measures) and by the results for conditioning sets up to size $k=2$.
The intervals for $k=1$ support the comparisons of Section~\ref{sec:ca}: on
Station~3, the intervals of the certified share of \GLIPcut{} and GLIP do not
overlap in either regime, and on Station~5 the loss reduction of \GLIPcut{}
lies above that of GLIP in both regimes. With $k=2$ there are 12{,}720
instead of 1{,}800 tested statements per data set. Within 300\,s, each encoding
certified at most one of the 30 fits per setting, the certified fits being
those whose warm start was already optimal, and both encodings returned the
warm start in 236 of the 240 fits (mean loss reduction at most 0.03). $k$-$\SEP$ and $\SHD$ are therefore essentially those of PC or FCI. $k$-$\SEP$ is computed on the tested statements, so its values for $k=1$ and $k=2$ refer to different sets of
statements.

\begin{table}[H]
  \centering\small
  \caption{Production-line benchmark for conditioning sets up to size $k=1$
  and $k=2$: share of fits certified within 300\,s, mean relative reduction
  of the loss of the PC or FCI warm start (Loss red.), mean $k$-$\SEP$ on the tested statements and mean $\SHD$ of the CPDAG or PAG against the true graph, for PC (DAG regime) or FCI (ADMG regime), GLIP and \GLIPcut{}, with 95\% intervals over the 30 data sets (Wilson intervals for the share certified).
  Best values in bold.}
  \label{tab:ca-full}
  \begin{tabular}{lllll}
\toprule
& Certified $\uparrow$ & Loss reduction $\uparrow$ & $k$-$\SEP$ $\downarrow$ & $\SHD$ $\downarrow$ \\
\midrule
\multicolumn{5}{l}{\emph{Station 3, DAG regime, $k=1$}} \\
\quad PC & -- & -- & \textbf{0.01} [0.01, 0.02] & \textbf{0.013} [0.010, 0.017] \\
\quad GLIP & 0.27 [0.14, 0.44] & 0.13 [0.04, 0.22] & \textbf{0.01} [0.01, 0.02] & 0.015 [0.012, 0.019] \\
\quad \GLIPcut{} & \textbf{0.93} [0.79, 0.98] & \textbf{0.24} [0.12, 0.35] & 0.02 [0.01, 0.02] & 0.018 [0.013, 0.022] \\
\multicolumn{5}{l}{\emph{Station 3, DAG regime, $k=2$}} \\
\quad PC & -- & -- & 0.02 [0.01, 0.02] & 0.013 [0.010, 0.017] \\
\quad GLIP & 0.03 [0.01, 0.17] & 0.00 [0.00, 0.00] & 0.02 [0.01, 0.02] & 0.013 [0.010, 0.017] \\
\quad \GLIPcut{} & 0.03 [0.01, 0.17] & \textbf{0.03} [0.00, 0.09] & 0.02 [0.01, 0.02] & 0.013 [0.010, 0.016] \\
\multicolumn{5}{l}{\emph{Station 3, ADMG regime, $k=1$}} \\
\quad FCI & -- & -- & 0.19 [0.19, 0.19] & 0.137 [0.132, 0.142] \\
\quad GLIP & 0.10 [0.03, 0.26] & 0.14 [0.07, 0.21] & 0.19 [0.18, 0.19] & 0.136 [0.132, 0.139] \\
\quad \GLIPcut{} & \textbf{0.73} [0.56, 0.86] & \textbf{0.32} [0.21, 0.44] & \textbf{0.18} [0.17, 0.19] & \textbf{0.134} [0.129, 0.139] \\
\multicolumn{5}{l}{\emph{Station 3, ADMG regime, $k=2$}} \\
\quad FCI & -- & -- & 0.20 [0.19, 0.20] & 0.137 [0.132, 0.142] \\
\quad GLIP & \textbf{0.03} [0.01, 0.17] & 0.00 [0.00, 0.00] & 0.20 [0.19, 0.20] & 0.137 [0.132, 0.142] \\
\quad \GLIPcut{} & 0.00 [0.00, 0.11] & 0.00 [0.00, 0.00] & 0.20 [0.19, 0.20] & 0.137 [0.132, 0.142] \\
\multicolumn{5}{l}{\emph{Station 5, DAG regime, $k=1$}} \\
\quad PC & -- & -- & 0.15 [0.15, 0.16] & \textbf{0.053} [0.052, 0.055] \\
\quad GLIP & 0.00 [0.00, 0.11] & 0.60 [0.51, 0.69] & 0.09 [0.08, 0.10] & 0.059 [0.055, 0.062] \\
\quad \GLIPcut{} & \textbf{0.17} [0.07, 0.34] & \textbf{0.83} [0.79, 0.88] & \textbf{0.07} [0.06, 0.08] & 0.058 [0.055, 0.062] \\
\multicolumn{5}{l}{\emph{Station 5, DAG regime, $k=2$}} \\
\quad PC & -- & -- & 0.16 [0.16, 0.17] & 0.053 [0.052, 0.055] \\
\quad GLIP & 0.00 [0.00, 0.11] & 0.00 [0.00, 0.00] & 0.16 [0.16, 0.17] & 0.053 [0.052, 0.055] \\
\quad \GLIPcut{} & 0.00 [0.00, 0.11] & 0.00 [0.00, 0.00] & 0.16 [0.16, 0.17] & 0.053 [0.052, 0.055] \\
\multicolumn{5}{l}{\emph{Station 5, ADMG regime, $k=1$}} \\
\quad FCI & -- & -- & 0.50 [0.49, 0.50] & 0.324 [0.322, 0.326] \\
\quad GLIP & 0.00 [0.00, 0.11] & 0.26 [0.21, 0.31] & 0.45 [0.45, 0.46] & 0.317 [0.312, 0.322] \\
\quad \GLIPcut{} & 0.00 [0.00, 0.11] & \textbf{0.49} [0.41, 0.58] & \textbf{0.40} [0.38, 0.42] & \textbf{0.309} [0.304, 0.313] \\
\multicolumn{5}{l}{\emph{Station 5, ADMG regime, $k=2$}} \\
\quad FCI & -- & -- & 0.52 [0.51, 0.53] & 0.324 [0.322, 0.326] \\
\quad GLIP & 0.00 [0.00, 0.11] & 0.00 [0.00, 0.00] & 0.52 [0.51, 0.53] & 0.324 [0.322, 0.326] \\
\quad \GLIPcut{} & 0.00 [0.00, 0.11] & 0.00 [0.00, 0.00] & 0.52 [0.51, 0.52] & 0.324 [0.322, 0.326] \\
\bottomrule
\end{tabular}

\end{table}

\end{document}